\documentclass{aa} 
 \usepackage[varg]{txfonts}
\usepackage{bbm}
\usepackage{fixmath}
\usepackage{graphicx}
\usepackage{caption}
\usepackage{subcaption}
\usepackage{booktabs}
\usepackage{multirow}
\usepackage[table]{xcolor}
\usepackage{siunitx}
\usepackage{natbib,twoopt}
\usepackage[hyphenbreaks]{breakurl}
\usepackage[breaklinks]{hyperref}
\bibpunct{(}{)}{;}{a}{}{,} 
\usepackage{orcidlink}
\usepackage{fancyvrb}          
\usepackage{todonotes}

\usepackage{upquote} 
\usepackage{listings}
\usepackage{chngcntr}
\definecolor{cobalt}{rgb}{0.06, 0.2, 0.65}
\hypersetup{
  colorlinks,
  citecolor=cobalt,
  linkcolor=[rgb]{0.8, 0.2, 1.0},
  urlcolor=cobalt,
}
\makeatletter
  \newcommandtwoopt{\citeads}[3][][]{\href{http://adsabs.harvard.edu/abs/#3}%
    {\def\hyper@linkstart##1##2{}%
     \let\hyper@linkend\@empty\citealp[#1][#2]{#3}}}
  \newcommandtwoopt{\citepads}[3][][]{\href{http://adsabs.harvard.edu/abs/#3}%
    {\def\hyper@linkstart##1##2{}%
     \let\hyper@linkend\@empty\citep[#1][#2]{#3}}}
  \newcommandtwoopt{\citetads}[3][][]{\href{http://adsabs.harvard.edu/abs/#3}%
    {\def\hyper@linkstart##1##2{}%
     \let\hyper@linkend\@empty\citet[#1][#2]{#3}}}
  \newcommandtwoopt{\citeyearads}[3][][]%
    {\href{http://adsabs.harvard.edu/abs/#3}
    {\def\hyper@linkstart##1##2{}%
     \let\hyper@linkend\@empty\citeyear[#1][#2]{#3}}}
\makeatother

\newcommand{\bmu}{\boldsymbol{\mu}}

\newcommand{\dinv}{\ensuremath{\mathrm{d}^{-1}}}
\newcommand{\dmdt}{\ensuremath{\Delta m \mid \Delta t}\xspace}

\def\gaia{\textit{Gaia}\xspace}
\def\gdr4{\textit{Gaia}~DR4\xspace}
\def\g{$G$\xspace}
\def\bp{$G_{\rm BP}$\xspace}
\def\rp{$G_{\rm RP}$\xspace}

\newenvironment{DIFnomarkup}{}{} 

\begin{document} 

\counterwithin{lstlisting}{section} 
\title{\gaia Data Release 4}
\subtitle{A neural network's view on organising 100 million variable sources using photometry and spectroscopy}
\titlerunning{\gaia DR4: A neural network's view on organising 100M variable sources}
\authorrunning{Huijse et al.}

\author{
P. Huijse\orcidlink{0000-0003-3541-1697}\inst{1}
\and
J. De Ridder\orcidlink{0000-0001-6726-2863}\inst{1}
\and
C. Aerts\orcidlink{0000-0003-1822-7126}\inst{1,2,3}
\and
L. Rimoldini\orcidlink{0000-0002-0306-585X}\inst{4}
\and 
B. Holl\orcidlink{0000-0001-6220-3266}\inst{4,5}
\and
N. Chornay\orcidlink{0000-0002-8767-3907}\inst{4}
\and
P. Gavras\orcidlink{0000-0002-4383-4836}\inst{6}
\and
M. Audard\orcidlink{0000-0003-4721-034X}\inst{5}
\and
C. Chaudet\orcidlink{0000-0003-2535-0202}\inst{4}
\and 
G. Jevardat de Fombelle\orcidlink{0000-0001-6166-8221}\inst{4}
\and
N. Mowlavi\orcidlink{0000-0003-1578-6993} \inst{5}
\and 
K. Nienartowicz \orcidlink{0000-0001-5415-0547}\inst{4,7}
\and
P. García-Lario\orcidlink{0000-0003-4039-8212} \inst{8}
\and 
D. W. Evans\orcidlink{0000-0002-6685-5998} \inst{9}
\and
M. Riello\orcidlink{0000-0002-3134-0935} \inst{9}
\and
L. Eyer\orcidlink{0000-0002-0182-8040}\inst{5}
}
\institute{
Institute of Astronomy, KU Leuven, Celestijnenlaan 200D, B-3001 Leuven, Belgium\\
\email{pablo.huijse@kuleuven.be}
\and
Department of Astrophysics, IMAPP, Radboud University Nĳmegen, PO Box 9010, 6500 GL Nĳmegen, The Netherlands
\and
Max Planck Institute for Astronomy, Koenigstuhl 17, 69117 Heidelberg, Germany
\and
Department of Astronomy, University of Geneva, Chemin d’Ecogia 16, 1290 Versoix, Switzerland
\and
Department of Astronomy, University of Geneva, Chemin Pegasi 51, 1290 Versoix, Switzerland
\and
Starion for European Space Agency (ESA), Camino bajo del Castillo, s/n, Urbanizaci\'on Villafranca del Castillo, Villanueva de la Ca{\~n}ada, 28692 Madrid, Spain
\and
Sednai S\`arl, Rue des Marbriers 4, 1204 Gen\`eve, Switzerland
\and
European Space Agency (ESA), European Space Astronomy Centre (ESAC), Camino Bajo del Castillo s/n, Urbanizaci\'on Villafranca del Castillo, 28692 Villanueva de la Ca{\~n}ada, Spain 
\and
Institute of Astronomy, University of Cambridge, Madingley Road, Cambridge CB3~0HA, United Kingdom
}

\date{Received ...; accepted ...}

\abstract
{\gaia Data Release 4 (\gdr4) provides epoch photometry, low resolution BP/RP mean spectra, and RVS mean spectra for millions of variable sources. Combining these heterogeneous data products into a single analysis framework is not straightforward, motivating the development of machine learning methods that can ingest and process multiple data types simultaneously.}
{We investigate how the variable sky organises itself into astrophysically meaningful groups when no classification scheme is imposed on it. To this end we use artificial neural networks to learn a representation of \gaia\ variables, in which sources with similar behaviour lie close together while no class labels are used.}
{We train two neural networks, one for bright sources (median $G \leq 15$\,mag) using all three data products, and one for faint sources ($G > 15$\,mag) using epoch photometry and BP/RP spectra only. Each compresses the \gaia data products of a source into 18 latent coordinates describing its variability. A two-dimensional projection is also computed for visualisation.}
{We publish these coordinates for 101\,836\,005 sources in the new \texttt{vari\_unsupervised} table. The representation separates all major variability classes in \gdr4, agrees closely with the supervised classification for the dominant ones, and resolves structure below the level of the class label, such as the pulsation modes of the RR\,Lyrae stars. Simple rectangular selections in the two published visualisation coordinates retrieve individual classes with purities between $0.58$ and $0.92$. Among them we recover the $\gamma$\,Doradus stars, a class of non-radial gravity-mode pulsators largely absorbed into the solar-like variables in \gdr4 supervised classification.}
{The learned representation provides an astrophysically meaningful description of \gaia\ variables that complements the supervised classification. We publish the latent coordinates and their projection so that the community can select, compare and explore \gaia\ variables on this basis.}

\maketitle
\nolinenumbers
\section{Introduction}

Large-scale time domain surveys have transformed the landscape of stellar variability research. Groundbased programmes such as OGLE \citep{OGLEEws}, SDSS \citep{SDSS9} and ZTF \citep{ZTF}, together with space missions like TESS \citep{2014SPIE.9143E..20R}, and \gaia \citep{DR1-DPACP-18}, have collectively produced (time series of) photometric and spectroscopic observations for billions of sources. The \gaia mission occupies a unique position in this effort. Its repeated, all-sky scanning over more than a decade yields multi-epoch photometry in three broad bands (\g, \bp, \rp) \citep{DR4-DPACP-281}, complemented by low-resolution BP/RP mean spectra \citep{DR4-DPACP-282} and, for brighter sources, mean spectra from the Radial Velocity Spectrometer \citep[RVS;][]{DR4-DPACP-241}, among several other data products. This combination of time domain and spectral information for the same sources, observed under homogeneous conditions, provides an unparalleled resource for variability studies \citep{DR4-DPACP-255}. 

\gaia Data Release~3 \citep[\gaia DR3;][]{DR3-DPACP-185} delivered epoch photometry and variability classification results for 12.4~million variable sources \citep{DR3-DPACP-165}, establishing the largest  catalogue of variable objects at the time. \gaia Data Release~4 \citep[\gdr4;][]{DR4-DPACP-297} represents a major step forward as photometric time series are published for all observed sources. Turning this unprecedented volume of time series into scientifically usable products requires automated methods to first separate variable from constant sources and then characterise the variability of the former. In \gdr4, sources are screened by a general variability detection step \citep[GVD;][]{DR4-DPACP-244}. Those identified as variable are passed to a supervised classification algorithm \citep{DR4-DPACP-258}. This assigns them to predefined variability classes using training sets built from cross matches with established catalogues \citep[][updated for DR4]{DR3-DPACP-177}. While supervised variability classification achieves high purity for well studied classes, it is inherently limited by the scope and completeness of the training set. 

Unsupervised and self-supervised learning methods offer a complementary perspective. Rather than fitting sources into a predetermined classification scheme, they learn structure directly from the data and can reveal groupings, gradients, and outliers that supervised methods may miss. Clustering algorithms such as mixture models and density based methods have long been applied to hand-crafted features extracted from astronomical data \citep[e.g.][]{sarro_clustering, clustering_dr2, audenaert_entropy}, while dimensionality reduction techniques have been used to cluster and visualise the distribution of \gaia sources in feature space \citep{GUASOM, princy_sdb_umap}. A common limitation of feature engineering approaches is their reliance on a predefined set of summary statistics, which may discard information that is relevant for distinguishing certain variability types.

Deep learning offers an alternative in which the representation itself is learned from the data \citep{bengio2013representation, Ting2026, astromer2026}. For example, autoencoders, trained to compress and reconstruct their input, extract compact latent representations in a self-supervised manner, requiring no class labels. Autoencoders applied to light-curves of variable stars have shown that minimally processed time series yield representations that rival hand crafted features for classification \citep{jamal2020, villar2021}. Variational autoencoders \citep[VAE;][]{kingma2014} add a probabilistic structure to this latent space, regularising it toward a standardized Gaussian prior and providing a generative model whose reconstruction quality serves as a direct diagnostic of the learned representation. Replacing the single Gaussian prior with a mixture of Gaussians, as in Variational Deep Embedding \citep[VaDE;][]{jiang2017}, gives the latent space the flexibility to accommodate several distinct centres instead of being pulled toward one. Each component then acts as a cluster, so that groups of similar objects emerge directly during training, without labels and without a separate clustering step. 

\citet{2025A&A...701A.150H} introduced a multimodal (i.e.~multiple types of data products) variational autoencoder framework for \gaia DR3 variable sources that ingests both \g band epoch photometry and BP/RP mean spectra. These VAEs compressed the time series and spectral data into a shared low-dimensional latent space. The resulting representation was shown to separate the major variability classes and revealed substructure that was astrophysically meaningful, including overdensities correlating with physical properties not explicitly used during training. That study was, however, limited to the subset of 4 million sources that had public epoch photometry as well as  mean spectra. 

This paper describes the extension of that methodology to \gaia DR4 and the production of the \texttt{vari\_unsupervised} table present in the \gaia archive\footnote{\url{https://gea.esac.esa.int/archive/}}. This table provides, for every primary source\footnote{Listing~\ref{lst:primaries} shows how to identify primary photometry.} deemed variable by the GVD classifier, an 18-dimensional latent representation with per-coordinate uncertainties and a two-dimensional projection intended for visualisation and for spatial queries in Astronomical Data Query Language (ADQL)\footnote{Examples can be found in Appendix~\ref{app:queries}.}. Three extensions with respect to \citet{2025A&A...701A.150H} are introduced. First, the RVS mean spectra are added as a third observational modality for sources brighter than median $G = 15$\,mag. Second, the shared latent space is structured by a Gaussian mixture prior following the VaDE formulation, instead of the original standard Gaussian prior of VAE. Third, the framework is applied on a much larger sample, yielding representations for 101\,836\,005 sources, a 25-fold increase over our previous \gaia DR3 results.

The information in the \texttt{vari\_unsupervised} table is designed to serve multiple use cases: 1) selection of a particular type of variable source, complementary to the \gdr4 supervised classification results, 2) recovery of populations that the supervised classification does not isolate, which we demonstrate for the $\gamma$\,Doradus pulsators (Sec.~\ref{sec:cmd}), and 3) enabling the community to explore the latent space for astrophysical discovery, including the identification of sources that fit no supervised class.

\section{Data} \label{sec:data}

\subsection{Input data}
\label{sec:input_data}
 
The model ingests three \gaia DR4 products per source: per field-of-view (FoV) epoch photometry in the \g band, low resolution BP/RP mean spectra, and, for sources brighter than median $G = 15$~mag, RVS mean spectra. The models are trained and evaluated solely on primary sources classified as variable with at least 40 FoV transits (epochs). This threshold is imposed so that the representations derived below are sufficiently populated and $90$\% of variable primary sources meet it. Of these sources, the $21\,047$ brighter than $G = 15$~mag that have BP/RP but no RVS mean spectrum were not processed. Fig.~\ref{fig:mag_distribution} shows the distribution of the median \g magnitude in this sample. 
From these three data products we produce four fixed-size inputs to the neural network. Figure~\ref{fig:nn_input_examples} shows examples of these preprocessed input representations for four sources spanning different variability classes, illustrating how the class-specific signal manifests across the four representations.

\paragraph{Epoch photometry.} Light-curves of recomputed FoV (RFoV) transit photometry in the \g band are used \citep[see Section 15.2.3.2][]{gaia_doc_var}. Additional pre-processing includes flagging non-finite values, observations with anomalously large photometric uncertainties\footnote{The $i$-th observation is flagged when its uncertainty $e_i$ exceeds $\text{median}(e) + 3 \cdot 1.4826 \cdot \text{MAD}(e)$, where MAD is the median absolute deviation.}, and isolated magnitude outliers. For the latter, an epoch is flagged when its magnitude falls outside $[Q_1 - 3 \cdot \text{IQR}, Q_3 + 3 \cdot \text{IQR}]$ where $Q_1$ and $Q_3$ are the first and third quartiles of the magnitude and $\text{IQR}=Q_3-Q_1$. Only light-curves with a single flagged epoch have it removed: when several epochs are flagged, they are all retained, since repeated excursions are more likely to trace genuine variability, such as eclipses or outbursts, than isolated instrumental artefacts.

From here, two complementary representations are then derived \citep{2025A&A...701A.150H}:
\begin{enumerate}
    \item \textit{Folded light-curves}: the time series is phase folded at twice the inverse of the dominant frequency, taken from the hybrid periodogram \citep{2017AJ....154..231S} and available as the \texttt{hybrid\_frequency} field of the \texttt{vari\_classifier\_feature} table \citep{DR4-DPACP-258}. This periodogram is preferred over a standard Lomb--Scargle analysis because it returns fewer frequencies associated with the satellite spin and its harmonics. Folding at twice the period ensures that both eclipses of an eclipsing binary appear when the periodogram returns half its orbital period. 
    Faint outliers are removed with a window filter over the ordered phases, the light-curve is shifted so that maximum brightness corresponds to phase zero, and the magnitudes are min--max normalised. During training, the folded light-curves are randomly subsampled or zero-padded to a fixed length of 200 epochs to enable batched processing. The published coordinates are computed source by source from all epochs of each light-curve, without subsampling or padding.    
    \item \textit{\dmdt maps}: all pairwise magnitude differences $|\Delta m|$ and time lags $\Delta t$ are binned into a two-dimensional grid \citep{2017ssci.conf..383M}. The $\Delta t$ axis is divided into bins defined by characteristic frequency scales with edges at periods of 2500, 1000, 500, 200, 100, 50, 20, 2, 0.33, 0.13, and 0.04\,days, while the $|\Delta m|$ axis spans 0 to 3\,mag in 20 uniform bins plus an overflow bin. Counts are normalised within each $\Delta t$ column to yield a conditional probability $P(\Delta m \mid \Delta t)$. Invalid bins, i.e.~those in a $\Delta t$ column with zero total counts, are masked during training. 
\end{enumerate}
 
\paragraph{BP/RP mean spectra.}
The internally calibrated BP and RP mean spectra \citep{DR4-DPACP-282}, sampled at 60 pseudowavelengths each, are clipped by five samples at each end (retaining samples 5--54) to mitigate edge effects.
The spectra are divided by a single scalar, the 99.5th percentile of the joint BP$+$RP flux, so that both bands are rescaled by the same factor and the flux ratio between them, and hence the colour information, is preserved.
This removes the overall flux level but not its imprint on the noise: at fixed spectral shape, fainter sources have noisier normalised spectra, so some magnitude information remains accessible through the scatter. 
We work in the sampled pseudowavelength domain rather than with the basis coefficients, since the coefficients are not localised and so cannot be associated with individual spectral features.

\paragraph{RVS mean spectra.}
The 961 pixel RVS mean spectra (846--870\,nm) are trimmed by 50 pixels on the blue end and 35 on the red end, yielding 876 usable pixels. 
NaN values and positive flux outliers exceeding four standard deviations above the mean are masked. The mask can clip the peaks of strong emission lines, but these are broad and remain largely intact. The spectra are then standardised to zero mean and unit standard deviation, producing values better suited for input to a neural network. Masked pixels are excluded from the reconstruction loss during training, ensuring that the neural network learns only from reliable spectral regions and is not penalised for failing to reproduce corrupted or missing data. Spectra exhibiting slopes in the continuum are not corrected as this in itself carries information that the model can extract.

\subsection{Training data}
\label{sec:training_data}

The networks are trained on the sources of the cross-match of \gdr4 detections with literature catalogues of variable stars \citep{DR3-DPACP-177}, i.e.~on known variables of all types, retaining only primary sources with GVD probability $> 0.5$ \citep{DR4-DPACP-244} and at least 40 FoV transits. Their literature class labels are not used in training. Two separate training sets are constructed, split at median $G = 15$~mag: $2\,047\,603$ bright sources, for which all data products are used, and $6\,535\,777$ faint sources, for which only the time series and BP/RP mean spectra are used. The trained networks are then applied to the full sample of Sect.~\ref{sec:input_data}, which is $3.2$ and $14.6$ times larger, respectively. The distributions of magnitude and amplitude of the bright training set follow those of the full sample (Fig.~\ref{fig:training_set}). The faint training set is brighter (median $G$ of $17.8$ against $18.7$~mag), and faint sources with a low amplitude for their magnitude are under-represented: $0.8$\% of them are in the training set, against $6.8$\% of all faint sources. The scan-angle filter of Sect.~\ref{sec:spurious} flags $8.6$\% and $12.2$\% of the bright and faint training sources, against $18.2$\% and $45.0$\% of the full samples. 

\section{Model architecture} \label{sec:architecture}
\begin{figure*}[t]
\centering
\includegraphics[width=0.99\textwidth]{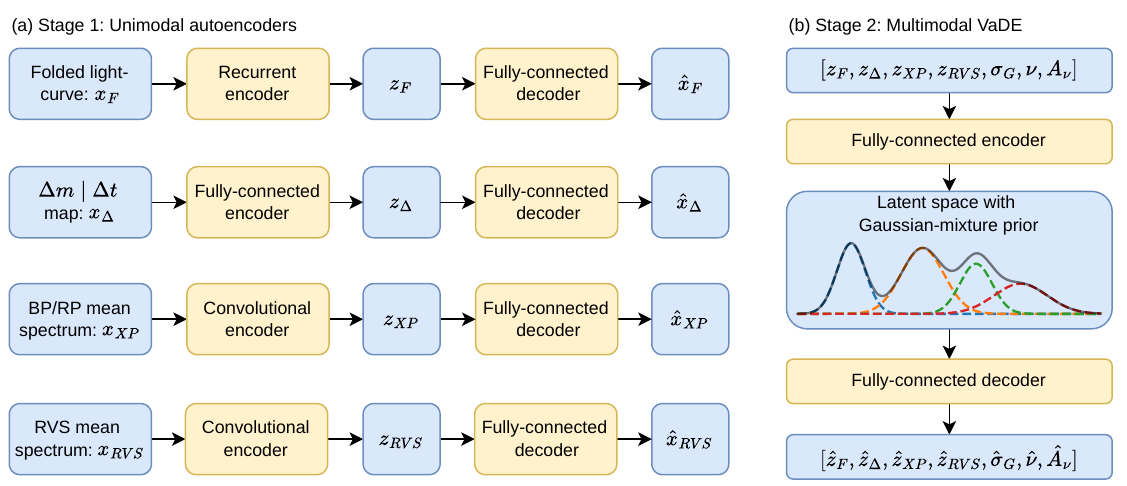}
\caption{Overview of the two-stage architecture.
\textbf{(a)} Each \gaia data product is compressed independently by its own autoencoder, using an encoder matched to the structure of that data product. \textbf{(b)} The latent variables are concatenated with three scalar features and passed to a VaDE network, which embeds them in an 18-dimensional latent space whose prior is a mixture of Gaussians. For faint sources the RVS branch is absent. Layer-level specifications, cost functions and optimisation details are given in Appendix~\ref{app:architecture}.}
\label{fig:architecture}
\end{figure*}

Our aim is to obtain, without using any label, a compact representation of each source such that sources of similar physical behaviour lie close together. Two considerations shape the design. First, the data products described in Sec.~\ref{sec:data} are very different objects: a sparsely and irregularly sampled time series, a pair of low-resolution spectra, and a moderate-resolution spectrum covering a single narrow window. 
Second, we want the latent space not merely to compress the data but to be regularised so that groups emerge on their own. 
These considerations lead to the two-stage architecture sketched in Fig.~\ref{fig:architecture}: one autoencoder per data product using an architecture matched to its structure, and a VaDE that fuses these descriptions into a single latent space whose prior is a mixture of Gaussians.

\subsection{Stage~1: unimodal autoencoders} \label{sec:stage1}

An autoencoder is a pair of networks trained jointly: an encoder that maps the input to a latent code, and a decoder that reconstructs the input from that code alone. We make the code much smaller than the input, so that the network can only succeed by retaining the information needed to reproduce the data and discarding the rest.
We train four such autoencoders, one per input representation, each producing a 16-dimensional vector. 
The reported uncertainties enter the reconstruction error as weights, so that the network is judged on how well it reproduces the data within errors rather than in absolute terms.
Detailed layer-level descriptions are given in Appendix~\ref{app:unimodal}. In what follows we focus on the rationale behind each design.

\paragraph{Folded light-curves:} The phase is expanded in a Fourier basis so that phases $0$ and $1$ are treated as neighbouring rather than as the two ends of an interval. 
A recurrent encoder reads the folded curve point by point and reduces it to a fixed-length description, without requiring the measurements to lie on a regular phase grid, while an attention layer weights each point by how much it constrains the shape, so that sparsely sampled but informative features such as narrow eclipse minima are not swamped by the well-sampled parts of the cycle.
The decoder predicts the magnitude at a requested phase, so the reconstruction is a continuous curve rather than a set of values tied to the epochs of a particular source.

\paragraph{\dmdt maps:} The map is passed to a fully connected encoder, so that every bin has its own weight and the network can learn what each combination of timescale and amplitude means. This is deliberate: unlike the pixels of an image, the bins of a \dmdt map are not interchangeable under translation, since a given position corresponds to a specific physical timescale. A convolutional encoder, which applies the same filters everywhere, would discard that information.

\paragraph{BP/RP mean spectra:} Two convolutional encoders process BP and RP separately, respecting the fact that they come from different instruments, and are combined only afterwards. The latent code captures the overall shape of the spectral energy distribution together with the strongest broad features.

\paragraph{RVS mean spectra:} A stack of convolutional layers compresses the spectrum, each layer halving its length while increasing the number of feature channels. The latent code is dominated by the \ion{Ca}{ii} triplet and the continuum shape, and so carries information on temperature, gravity, and line broadening that photometry cannot provide.

\subsection{Stage~2: a multimodal VaDE} \label{sec:stage2}

The four latent codes are concatenated into a vector of 64 dimensions, or 48 in the faint regime. To this we append three scalars that the preprocessing removed or that the codes cannot recover: the standard deviation of the \g light-curve $\sigma_G$, the frequency used for folding $\nu$, and the amplitude associated with that frequency $A_\nu$. All three are transformed with a base-10 logarithm because they span several orders of magnitude. Neither the stage-1 codes nor the scalars are otherwise standardised: the relative weight of each block in the reconstruction loss is set by its normalisation (Appendix~\ref{app:vade}).
 
This vector is embedded into an 18-dimensional latent space by a VaDE network, a variational autoencoder whose prior over the latent variable is a mixture of $K = 50$ Gaussians rather than a single one. $K$ is an upper bound on the number of groups the model may use, not a prediction of how many it will find. The encoder returns a distribution rather than a point, and the width of this distribution is published as the latent uncertainty of each source. This width measures the resolution of the latent space at the position of a source, i.e.~the range of latent positions whose decoded representations cannot be distinguished at the model's typical reconstruction accuracy, rather than the quality of its data; it is derived, and compared with the effect of the measurement errors, in Appendix~\ref{app:uncertainties}.
The training objective is the sum of two terms,
\begin{equation}
    \mathcal{L} = \mathcal{L}_{\mathrm{rec}} + \beta\,\mathcal{L}_{\mathrm{KL}} ,
    \label{eq:loss}
\end{equation}
where $\mathcal{L}_{\mathrm{rec}}$ measures how well the input vector is reconstructed, with each modality contributing equally irrespective of its dimensionality, and $\mathcal{L}_{\mathrm{KL}}$ is a Kullback--Leibler divergence measuring the mismatch between the distribution returned by the encoder and the Gaussian-mixture prior. The weight $\beta$ controls the trade-off: a small value yields a latent space that preserves detail but is poorly clustered, a large value yields compact clusters that have discarded real structure. We set $\beta = 0.25$ in the bright regime and $\beta = 0.2$ in the faint regime, both determined by cross-validation (Sect.~\ref{sec:training}). The explicit form of these terms and the architectural details are given in Appendix~\ref{app:vade}.

\subsection{Training and visualisation}
\label{sec:training}
 
All models are implemented in PyTorch \citep{PYTORCH}. In each regime the training sources of Sect.~\ref{sec:training_data} are split at random into training, validation and test subsets in an 80/10/10 proportion, and the same split is used for both stages. The unimodal autoencoders are trained first and independently. Their weights are then frozen and used to encode the training sources, and the resulting codes are passed to the VaDE stage, which is trained separately. Optimisation settings are listed in Appendix~\ref{app:training}. The validation set provides the stopping criterion for both stages. The only hyperparameter selected by cross-validation is the weight $\beta$ in Eq.~(\ref{eq:loss}). For each value from 0.1 to 1 in steps of 0.05 we trained the VaDE and computed the reconstruction term of the loss on the validation set. Since the reconstruction error grows with $\beta$, we chose the largest value for which it exceeds its minimum by less than 1\%. Class labels are never used in training or in the choice of $\beta$, and enter only in the validation of the resulting representation (Sec.~\ref{sec:classification}).

For the visualisation of the latent space, a neural network is trained to project the 18-dimensional VaDE latent means to two dimensions, using the UMAP cost function \citep{2018arXivUMAP} as its training objective \citep[parametric UMAP;][]{SMG2020}. 
This cost preserves neighbourhood structure rather than distances, so the projection is useful for identifying groups and their neighbours, though distances between them may be distorted.
Because the projection is a neural network, it can be applied to sources not seen during training and scales to the full catalogue (Appendix~\ref{app:umap}).

\section{Results} \label{sec:results}

The published \texttt{vari\_unsupervised} table contains the latent space coordinates and their two-dimensional projection for a total of 101\,836\,005 sources. These correspond to the subset of primary sources with GVD probability greater than 0.5 and at least 40 observations after filtering out unreliable points. 
Two models were trained independently, distinguished in the table by the \texttt{model\_name} field, and their outputs must be treated as separate latent spaces. The bright model (\texttt{VADE\_BRIGHT}) was applied to 6\,472\,477 sources with median \g~$\leq 15$\,mag, while the faint model (\texttt{VADE\_FAINT}) was applied to 95\,363\,528 sources with median \g~$> 15$\,mag.

Each source is described by its identifier \texttt{source\_id}, 18 latent coordinates and their associated uncertainties, stored in the array fields \texttt{latent\_coordinates} and \texttt{latent\_coordinates\_error}, respectively. Three of the 18 latent coordinates of the bright model and four of the faint model are inactive: they take the same value for all sources and carry no information. These are the elements with indices 1, 5 and 14 in the bright model and 4, 12, 14 and 17 in the faint model, counting from zero (Appendix~\ref{app:unc_latent}). The two-dimensional projection of the latent space is provided as scalar fields (\texttt{visualization\_coordinate1}, \texttt{visualization\_coordinate2} and their errors) to facilitate spatial queries via ADQL (see example in Sec.~\ref{sec:cmd}).
In what follows we validate and explore these latent spaces.

\subsection{Filtering scan-angle-induced spurious variability}
\label{sec:spurious}

Before validating the astrophysical structure recovered in the latent space, we first investigate the occurrence of spurious variability in our sample. We focus on artificial (periodic) scan-angle dependent signals imprinted on the time series due to source structure (multiplicity or extendedness) or pollution from close-by bright sources in combination with \gaia's scanning law. The origin of these signals, and the statistics developed to identify them, were described in detail by \citet{DR3-DPACP-164}. In DR4, this set of statistics has been extended and is published in the \texttt{spurious\_signal} table of the \gaia archive for 1.98 billion sources and described in \citet[][see Section 15.19]{gaia_doc_var}.

The imprint of these signals is apparent in the distribution of the dominant frequency recovered from each \g time series with the hybrid periodogram (Fig.~\ref{fig:frequencies}). Two families of artificial concentrations stand out. 
The first is a comb of peaks between $0.005$~\dinv ($200$~d) and $0.1$~\dinv ($10$~d), matching the frequencies reported by \citet{DR3-DPACP-164} and related to the $63$~d precession period of the spin axis during the nominal scanning law (Eq.~\ref{eq:comb}).  
The second consists of harmonics of the $4$~\dinv spin frequency, strongest at $12$ and $16$~\dinv, which arise when the spectral window of the sampling is reproduced in the periodogram.
The two families, their origin, and the frequency intervals we associate with them are described in Appendix~\ref{app:spurious_comb}.
Millions of sources in our sample have a dominant period that is set by scanning-law related and scan-angle dependent signals rather than by astrophysics. We stress that this does not imply that they show no genuine variability, only that the dominant period recovered for them is not a meaningful one.

\begin{table}[t]
\caption{Adopted scan-angle filter based on the \texttt{phot\_g\_scanangle\_sig24} (\texttt{sig24}) and \texttt{astro\_scanangle\_sig35} (\texttt{sig35}) significances from the \gdr4 \texttt{spurious\_signal} table. Null significances indicate a value below the publication floor and are treated as unity.}
\label{tab:rules}
\centering
\small
\begin{tabular}{ll}
\hline
Regime & Flagged as spurious if \\
\hline
$G<15$    & $\mathtt{sig24}>7.984$, \textbf{or} \\
          & $5.469<\mathtt{sig24}\leq7.984$ \textbf{and} $\mathtt{sig35}>3.715$ \\[2pt]
$G\geq15$ & $\mathtt{sig24}>7.206$ \\
\hline
\end{tabular}
\end{table}

To remove the sources affected by scan-angle dependent signals we calibrate a filter on the \texttt{spurious\_signal} statistics alone. The calibration is described in Appendix~\ref{app:spurious_clf}: a shallow decision tree is trained to separate sources whose dominant frequency falls on a comb frequency and is unconfirmed in the literature from sources whose period is confirmed, independently in each brightness regime. The resulting criteria are given in Table~\ref{tab:rules} and applying them to our sample flags $18.17$\% of the bright sources and $44.96$\% of the faint sources, leaving 57\,786\,405 for the analysis that follows. 

\begin{figure*}[t]
\centering
\begin{subfigure}{0.49\textwidth}
  \centering
  \includegraphics[width=\linewidth]{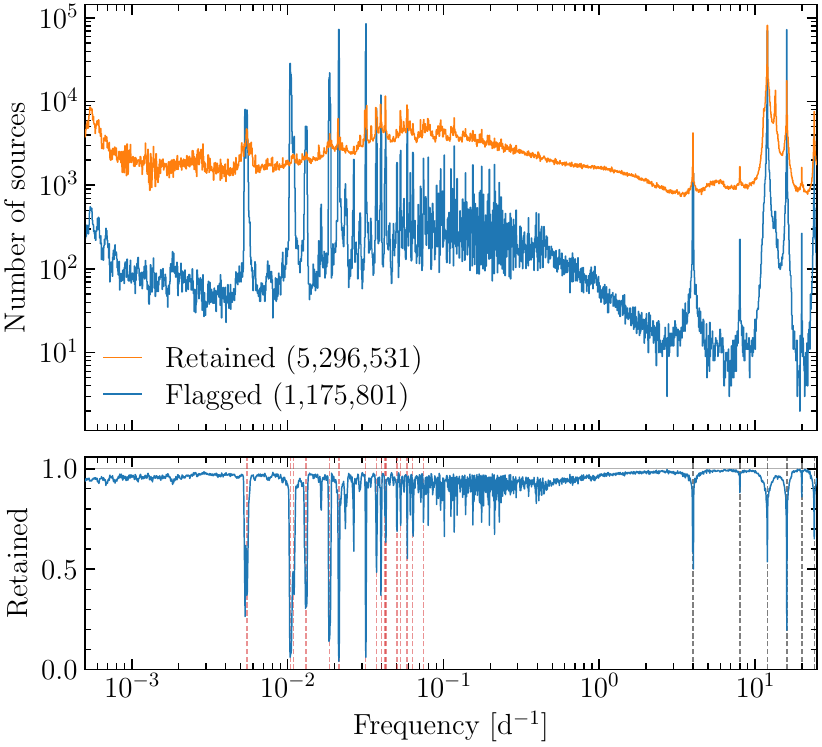}
  \caption{}
  \label{fig:filter_bright}
\end{subfigure}
\hfill
\begin{subfigure}{0.49\textwidth}
  \centering
  \includegraphics[width=\linewidth]{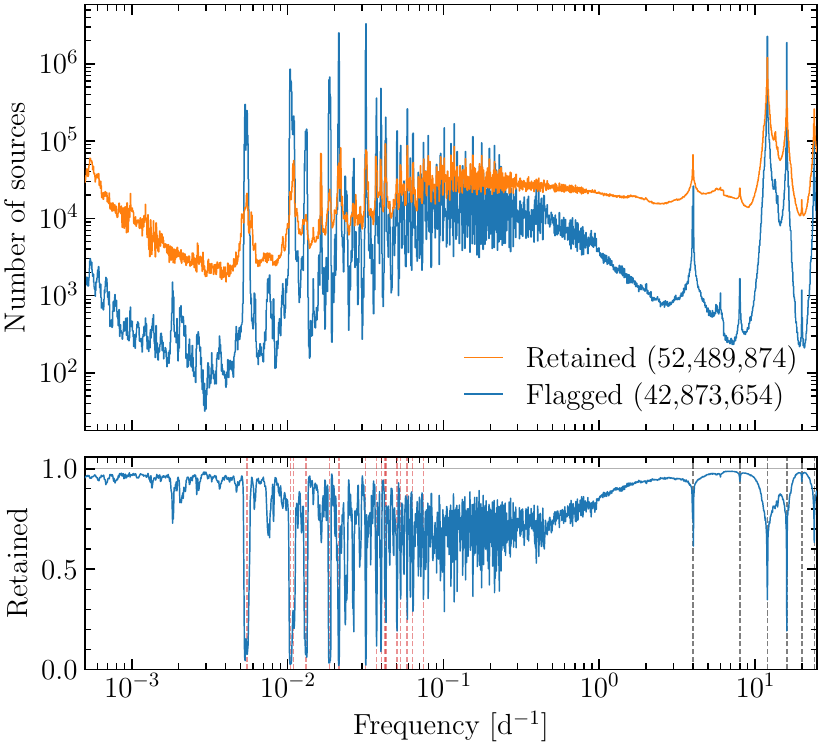}
  \caption{}
  \label{fig:filter_faint}
\end{subfigure}
\caption{Effect of the filter on the frequency distribution, for the bright (\subref{fig:filter_bright}) and faint (\subref{fig:filter_faint}) samples. \emph{Upper panels:} the flagged and retained sources, which together comprise the full sample. \emph{Lower panels:} the fraction of sources retained in each frequency bin. Dotted lines mark the scan-angle comb of frequencies (red) and the harmonics of the 4~\dinv spin frequency (black).}
\label{fig:filter}
\end{figure*}

The impact of the filters on the frequency distribution is shown in Figs.~\ref{fig:filter_bright} and~\ref{fig:filter_faint}, for the bright and faint samples, respectively. 
For the bright sample, the flagged sources are confined almost entirely to the scan-angle frequencies: the retained fraction is flat at $0.95$--$1.0$ between them and falls to $0.05$--$0.3$ on them.
In the faint sample, the notches are equally deep, but the retained fraction is additionally suppressed to $0.5$--$0.7$ across the interval $0.01$--$1$~\dinv, recovering to unity above $2$~\dinv.
This suppression extends beyond the resolved comb of \citet{DR3-DPACP-164}, which reaches only to $0.1$~\dinv. Above this frequency the combined aliases of the scan-angle families (Eq.~\ref{eq:comb}) form a near-uniform grid whose lines blend into a quasi-continuum. We tentatively attribute the broad suppression to this unresolved continuation of the comb rather than to a separate broadband systematic.
The harmonics of the spin frequency at 12 and 16~\dinv are nonetheless removed at 50--60\% and 80\%, although they belong to an artefact family absent from the training labels, indicating that the filter recognises scan-angle-affected sources rather than the particular frequencies used to define them.
Since the calibration sample contains only variables with a reliable literature period, we also measured the flagged fraction for each variability type of our literature cross-match, using only sources that could not have entered the training of the filter (Appendix~\ref{app:spurious_classes}). Strongly periodic variables are rarely flagged (at most $2.2$\%) and weakly periodic ones, a group that also includes irregular variables, at $2$--$20$\%, whereas $44$\% of the faint sources catalogued as constant and $62$\% of the faint galaxies are flagged.

\subsection{Recovering the variability classes from the latent space}
\label{sec:classification}

To assess whether the latent representation is discriminative with respect to the variability classes, we compare it with two sets of labels related to the supervised classification of \citet{DR4-DPACP-258}. The first, the reference labels, are those of its training set: about one million sources from the literature cross-match of \citet{DR3-DPACP-177} with trustworthy, non-conflicting labels \citep[][Section~15.4.4]{gaia_doc_var}, published as a separate data set (see Acknowledgements). Each source is a positive or negative example for each of 48 classes; we take its positive classes, replace subclasses by their parent class (e.g.~RRAB by RR), and keep the one with the highest priority in the selection of \citet{DR4-DPACP-258} when they are compatible (a class and its subclass, or a physical class and a timescale class), discarding the $803$ sources with incompatible classes. The second set, the predicted labels, are the best classes of the supervised pipeline (\texttt{classifier\_best\_class\_name}) for the sources outside its training set (\texttt{used\_in\_training=False}; Listing~\ref{lst:with_labels_query}); for the training sources this column is also a prediction and is not used. The class abbreviations are listed in Table~\ref{tab:class_names}, and the two regimes are analysed separately.
All $50$ mixture components of the VaDE (Sect.~\ref{sec:stage2}) are used in both models. Most are dominated by one class (a median share of $89$\% in the bright and $76$\% in the faint model), but populous classes are split among several components.

\subsubsection{Comparison against the reference labels}
\label{sec:vs_literature}

We discarded classes with fewer than $100$ members and excluded the two classes that describe a variability timescale rather than a physical origin, the slow irregular (L) and short-timescale (S) variables \citep{2018A&A...620A.197R}. The SCP uses them only as a fallback when no more informative class applies \citep{DR4-DPACP-258}, and they overlap with physical classes, L mostly with LPV and S with many. Excluding their $56\,592$ and $1257$ members does not exclude the physical classes with long or short periods, such as LPV, DSCT\,|\,SXPHE, SDB and WD, which are retained as classes of their own.
This left $140\,227$ and $358\,943$ labelled sources separated into $18$ and $19$ classes, for the bright and faint regimes. Of the classes listed in Table~\ref{tab:class_names}, only GALAXY is significantly affected by the scan-angle filters defined in Sec.~\ref{sec:spurious} ($19$\% retained), as expected given that this class was defined from its spurious light-curve variability \citep{DR3-DPACP-165}.
A quarter of the sources of each class form the test set, and the rest are used for fitting and cross-validation; the split is the same for all classifiers, and Table~\ref{tab:class_names} gives the number of sources per class. Almost all the test sources were also used to train our networks ($35\,055$ of $35\,057$ in the bright and $88\,107$ of $89\,736$ in the faint regime; Sect.~\ref{sec:training_data}). The test set therefore measures how well the classes are separated in the latent space, not how the method performs on sources it has not seen.

We trained two classifiers on the latent coordinates: a $k$-nearest-neighbours classifier (KNN), which predicts the class of a source from the labelled sources closest to it in the latent space, and a gradient-boosted tree ensemble (XGBoost, abbreviated XGB in Table~\ref{tab:classifier_comparison}), which can use complex non-linear decision boundaries. To compare the latent representation with the features of the supervised classification, we also trained XGBoost on the $42$ numeric features of \texttt{vari\_classifier\_feature}, and on these features together with the latent coordinates. The SCP uses further inputs and its own training procedure \citep{DR4-DPACP-258}, so the feature-based classifier is not a reproduction of the SCP, but a comparison of the two representations with the same classifier, labels and test sources.
The latent coordinates are used at their native scale, without the inactive dimensions, and only their point estimates are used; their uncertainties are not propagated into the classification.
The hyperparameters of each classifier were selected by stratified five-fold cross-validation on the fitting set, optimising the macro-averaged $F_1$ score, independently for the bright and faint models; the search and the selected settings are given in Appendix~\ref{app:metrics}.
We report two complementary metrics: the macro-averaged $F_1$, which weighs all classes equally, and the support-weighted $F_1$, dominated by the most populous classes. Their definitions are also given in Appendix~\ref{app:metrics}. 

\begin{table}[t]
\centering
\setlength{\tabcolsep}{3pt}
\caption{Macro- and support-weighted $F_1$ scores on the held-out test set of the sources with reference labels, for classifiers trained on the latent coordinates, on the features of \texttt{vari\_classifier\_feature}, on both together, and on the two visualisation coordinates (2d). Uncertainties are bootstrap standard deviations.}
\label{tab:classifier_comparison}
\begin{tabular}{lcccc}
\toprule
 & \multicolumn{2}{c}{Bright} & \multicolumn{2}{c}{Faint} \\
\cmidrule(lr){2-3}\cmidrule(lr){4-5}
Classifier (input) & $F_1^{\rm macro}$[\%] & $F_1^{\rm wt}$[\%] & $F_1^{\rm macro}$[\%] & $F_1^{\rm wt}$[\%] \\
\midrule
KNN (latent)     & $75.9 \pm 0.8$ & $94.7 \pm 0.1$ & $73.9 \pm 0.5$ & $94.0 \pm 0.1$ \\
XGB (latent)     & $79.8 \pm 0.8$ & $95.4 \pm 0.1$ & $78.2 \pm 0.5$ & $94.9 \pm 0.1$ \\
XGB (features)   & $70.1 \pm 0.9$ & $94.1 \pm 0.1$ & $81.9 \pm 0.5$ & $96.0 \pm 0.1$ \\
XGB (both)       & $81.8 \pm 0.8$ & $96.1 \pm 0.1$ & $83.9 \pm 0.4$ & $96.3 \pm 0.1$ \\
KNN (2d)         & $64.5 \pm 0.9$ & $93.0 \pm 0.1$ & $64.4 \pm 0.6$ & $89.8 \pm 0.1$ \\
\bottomrule
\end{tabular}
\end{table}

Table~\ref{tab:classifier_comparison} lists the two metrics in both regimes. The support-weighted $F_1$ is at least $94\%$ for all classifiers on the latent coordinates or the features, so the populous classes are well recovered whatever the representation, and the differences lie in the macro-averaged $F_1$, i.e.~in the rarer classes. On the latent coordinates, XGBoost improves on the KNN by $3.9$ points in macro-averaged $F_1$ in the bright and $4.3$ in the faint regime, so most of the class information is accessible to simple distances between sources.
In the bright regime the latent coordinates give a higher macro-averaged $F_1$ than the features ($79.8$ against $70.1\%$ with XGBoost), mainly through WR, SYST, BCEP, YSO and CP, while the features separate ELL and RS better. In the faint regime the features score higher ($81.9$ against $78.2\%$), mostly on ACV, SDB, RS, WD and YSO. In both regimes the combination of the two is the best classifier ($81.8$ and $83.9\%$), so each representation carries class information that the other lacks.
In what follows we use the KNN on the latent coordinates, which relates each source directly to its nearest labelled analogues and whose vote fraction serves as a confidence (Sect.~\ref{sec:unlabeled}).

For reference, the last row of Table~\ref{tab:classifier_comparison} reports the performance of a KNN classifier trained on the two visualisation coordinates alone. The support-weighted $F_1$ decreases by $2$--$4$ points, so the projection preserves most of the neighbourhood structure of the dominant classes. The macro-averaged score decreases by $10$--$11$ points, driven mainly by the recall of EP, WR and YSO in the bright and of CEP, MICROLENSING and WD in the faint regime. The visualisation coordinates can thus be read as a faithful map of the main variability classes and we exploit them in Sec.~\ref{sec:atlas} to chart the latent space.

\begin{figure*}
\centering
\includegraphics[width=0.99\textwidth]{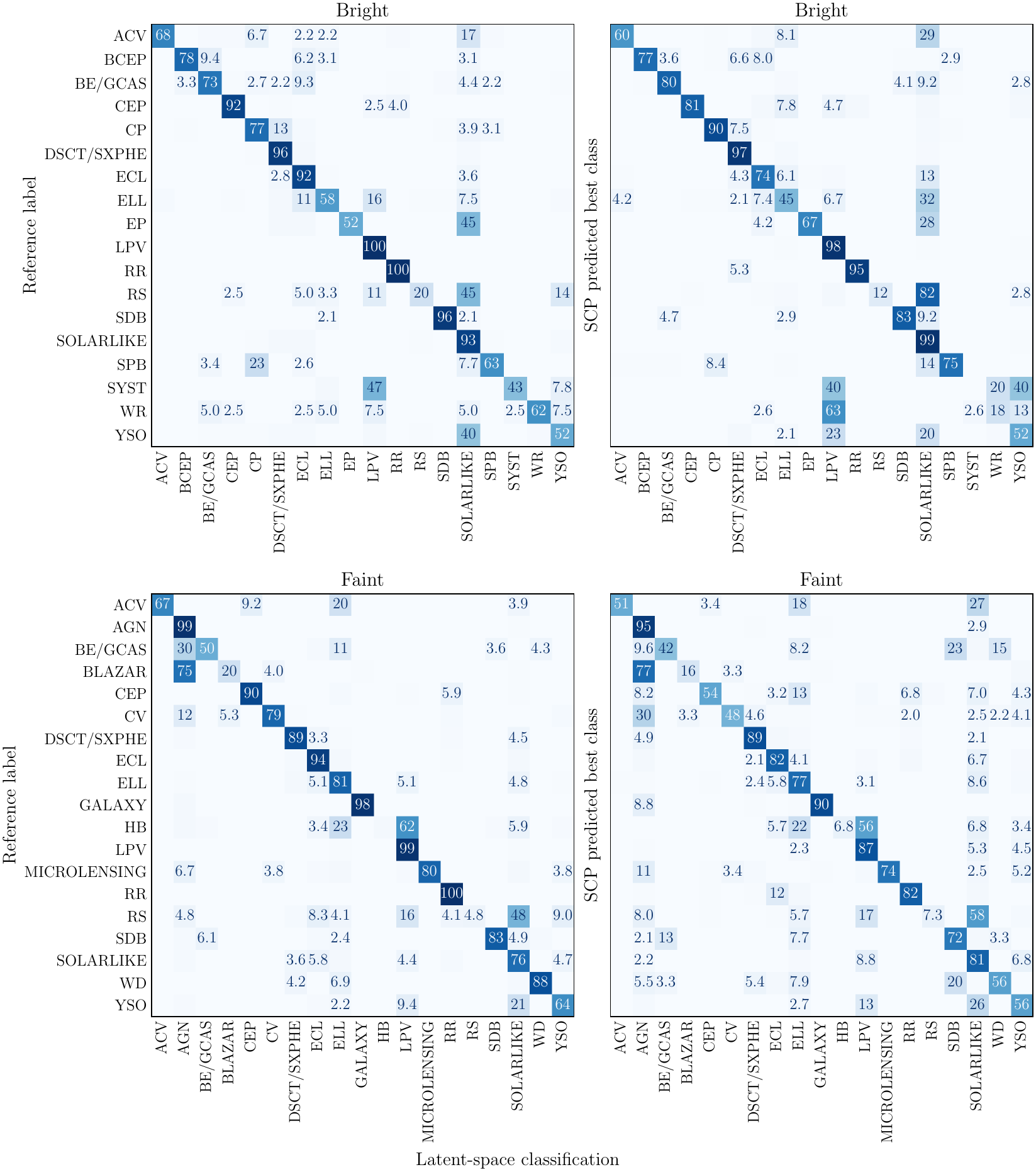}
\caption{Row-normalised confusion matrices comparing the supervised classifications from \texttt{vari\_classifier\_result} and the latent-space prediction of the KNN classifier, for the bright (top) and faint (bottom) regimes. In all panels the horizontal axis is the class predicted from the $18$ latent coordinates. The vertical axis differs by column: in the left panels it is the reference label of the held-out test sources, so these matrices measure the accuracy of the latent representation against the reference labels. In the right panels it is the best class predicted by the supervised classifier for sources used to train neither the supervised classifier nor our networks, so these matrices measure the agreement between the two classifications on sources that neither has seen. The two are not fully independent (Sect.~\ref{sec:vs_predicted}). Values are given in percentages and rows sum to 100. The diagonal gives the recall (left) or the agreement rate (right) per class. Values below $2\%$ are omitted for clarity. Note that the bright and faint samples contain different sources and, in part, different classes, so the two regimes are not directly comparable on a per-source basis.}
\label{fig:supervised}
\end{figure*}

The top-left panel of Fig.~\ref{fig:supervised} shows the confusion matrix of the KNN classifier of the bright sample against the reference labels. LPV, RR, SDB, DSCT\,|\,SXPHE, SOLARLIKE, ECL and CEP are recovered with a recall above $90\%$, and BCEP, CP and BE\,|\,GCAS between $73$ and $78\%$. The remaining classes fall below $70\%$, down to $43\%$ for the symbiotic variables (SYST) and $20\%$ for the RS\,CVn systems (RS).
The largest off-diagonal terms connect classes that share astrophysical properties. SPB stars are predicted as CP in $23\%$ of cases; both are main-sequence B-type stars with periods of the order of a day. ACV variables, the rotating, spotted magnetic subset of the chemically peculiar stars with which they were merged in DR3 \citep{DR3-DPACP-165}, are predicted as SOLARLIKE ($17\%$) or CP ($7\%$). The symbiotic variables are predicted as LPV in $47\%$ of cases, as the cool-giant component of a symbiotic system may dominate its photometric variability. The fractions of YSOs ($40\%$) and RS\,CVn systems ($45\%$) predicted as SOLARLIKE are likewise expected, as all three are characterised by rotational modulation of magnetically active, spotted surfaces.
Interestingly, $45\%$ of the exoplanetary transits (EP) are also assigned to SOLARLIKE. Eclipses of a planetary companion produce a shallow, narrow dip that, once folded, may be poorly distinguished from the quasi-periodic modulation of an active star, particularly at low signal-to-noise. 

The bottom-left panel of Fig.~\ref{fig:supervised} repeats this comparison for the faint sample. RR, AGN, LPV and GALAXY are recovered with a recall above $95\%$, GALAXY even though it was heavily reduced by the scan-angle filters. ECL, CEP, DSCT\,|\,SXPHE, WD, SDB, ELL and MICROLENSING are recovered between $80$ and $95\%$, and CV, SOLARLIKE, ACV and YSO between $64$ and $79\%$.
The remaining classes are markedly harder to isolate. BE\,|\,GCAS stars are recovered at $50\%$, with $30\%$ assigned to AGN. Blazars are recovered at $20\%$, with $75\%$ assigned to AGN, an overlap expected from the fact that blazars are themselves a subclass of AGN. The RS\,CVn systems are recovered only $5\%$ of the time, leaking mostly into SOLARLIKE and secondly into LPV. Heartbeat stars (HB) constitute the most confused class of all: only $2\%$ are recovered, with the rest mostly dispersed between LPV and ELL, indicating that the latent space does not reserve a distinct region for HB stars.

\subsubsection{Comparison against the predicted labels}
\label{sec:vs_predicted}

Outside its training set, the supervised classification pipeline \citep[SCP;][]{DR4-DPACP-258} assigned a best class to many more sources. To compare the two classifications on sources that neither has seen, we exclude those that were used to train our networks (Sect.~\ref{sec:training_data}), and keep those whose best class is one of the classes of Sect.~\ref{sec:vs_literature}, which leaves $1.45$ million bright and $5.68$ million faint sources after the scan-angle filter.
Using the KNN classifier of Sec.~\ref{sec:vs_literature}, we infer their classes from the latent coordinates and compare them against the SCP labels. The right-hand panels of Fig.~\ref{fig:supervised} show the resulting confusion matrices, with the SCP prediction taken as reference. We stress that this reference is itself a (probabilistic) prediction and carries its own uncertainty, so the off-diagonal terms quantify the agreement between two classifications rather than an error rate. The two are not fully independent: the KNN is trained on the reference labels, which are the training labels of the SCP, and the folding frequency given to the VaDE (Sect.~\ref{sec:stage2}) is taken from the feature table used by the SCP.

Overall, the two classifications agree for $97.4\%$ of the bright and $82.1\%$ of the faint sources.
In the bright sample (top-right panel), SOLARLIKE, LPV, DSCT\,|\,SXPHE and RR agree above $90\%$. The latent representation and the supervised features agree at this level although, apart from the shared labels and folding frequency, they are derived by very different methods, and none of these sources was used to train our networks.
ECL agree at $74\%$, with $13\%$ assigned to SOLARLIKE. The other disagreements are concentrated in the same rare or composite classes as in the previous subsection: most RS ($82\%$) and part of ELL ($32\%$), ACV ($29\%$) and EP ($28\%$) are predicted as SOLARLIKE, and YSO are divided between LPV and SOLARLIKE.

In the faint sample (bottom-right panel), AGN, GALAXY and DSCT\,|\,SXPHE agree at about $90\%$ or more, and LPV, RR, ECL and SOLARLIKE above $80\%$. The lower overall agreement comes mostly from the most populous class: $19\%$ of the $3.1$ million SOLARLIKE are predicted as other classes, mainly LPV and YSO. As against the reference labels, the blazars are mostly ($77\%$) predicted as AGN, and so are $30\%$ of the CVs. WD and BE\,|\,GCAS are often assigned to SDB ($20$ and $23\%$), and $12\%$ of the SCP RR\,Lyrae are predicted as ECL, a confusion that does not occur against the reference labels.

\subsubsection{Recovery in the unlabelled set} \label{sec:unlabeled}

Finally, we consider the sources that received no classification of any kind: they are not in the literature cross-match and were not assigned a class by the SCP. After removal of the sources affected by scan-angle signals, this sample contains $2.0$ million sources in the bright regime. We apply the KNN classifier of Sec.~\ref{sec:vs_literature} to their latent coordinates and focus on the identification of high-confidence candidates per class, rather than on a complete classification of the sample. The confidence of a KNN prediction is quantified by the vote fraction, i.e.~the share of the inverse-distance weights of the $k$ nearest labelled neighbours that belongs to the predicted class. We calibrated a per-class confidence threshold on the held-out test set of Sect.~\ref{sec:vs_literature}, defined as the smallest vote fraction at which the purity of the selected candidates reaches a target of $95\%$.

In the bright regime, $1.51$ million sources ($75\%$ of the unlabelled set), distributed over nine classes, pass these thresholds. They are dominated by SOLARLIKE ($732\,690$) and LPV ($681\,244$), which relative to the sources classified by the SCP in the bright sample \citep{DR4-DPACP-258} represent extensions of $+75\%$ and $+42\%$, respectively. That the unlabelled sources are predominantly low-amplitude rotational variables and cool giants is expected, as these are the regimes in which existing censuses are least complete. Both sets of candidates have a median standard deviation of $0.005$~mag in $G$, against $0.014$ (LPV) and $0.007$~mag (SOLARLIKE) for the sources with that best class, and about a third of them have a period false-alarm probability (FAP) above $1\%$, twice the fraction among the classified sources. Their GVD probabilities, which rest mostly on the scatter of the light curves and on correlated variability in BP and RP rather than on a period, are somewhat lower but mostly well above the threshold of $0.5$ (medians of $0.93$ and $0.98$, with $7$ and $5\%$ below $0.6$), so most of them are likely low-amplitude variables without a significant period.

For such sources the folding frequency is set by the time sampling rather than by the star: $6$--$10\%$ of the candidates of most classes, and $4.5\%$ of the classified sources, have folding frequencies between $11.5$ and $12.5$~\dinv, around three times the spin frequency, about half of them without a significant period. For the classes defined by a periodic signal we therefore count only the candidates with ${\rm FAP}<1\%$ and a folding frequency outside this window. This leaves $20\,561$ of the $60\,829$ DSCT\,|\,SXPHE candidates, an increase of $66\%$ over the classified sample, together with $7728$ ELL ($+52\%$), $1534$ CP ($+50\%$), $1416$ ECL ($+1\%$), $221$ CEP ($+7\%$) and $26$ RR ($+0.2\%$). The cut is conservative for ECL, whose eclipses are poorly detected by a Lomb--Scargle periodogram ($32\%$ of the classified ECL have ${\rm FAP}>1\%$), while the small numbers of CEP and RR candidates reflect the near-completeness of existing catalogues of classical pulsators. The $2110$ BE\,|\,GCAS candidates ($+58\%$), whose variability is mostly irregular, are counted without these cuts.

We stress that the purities are calibrated on the sources with a reference label; since the unlabelled sources are systematically fainter and of lower amplitude, and the KNN has no class for non-variable sources, the true purity may be lower than the nominal $95\%$.


\subsection{A variability atlas of the latent space} \label{sec:atlas}

\begin{figure}[t]
\centering
\begin{subfigure}{\linewidth}
  \includegraphics[width=\linewidth]{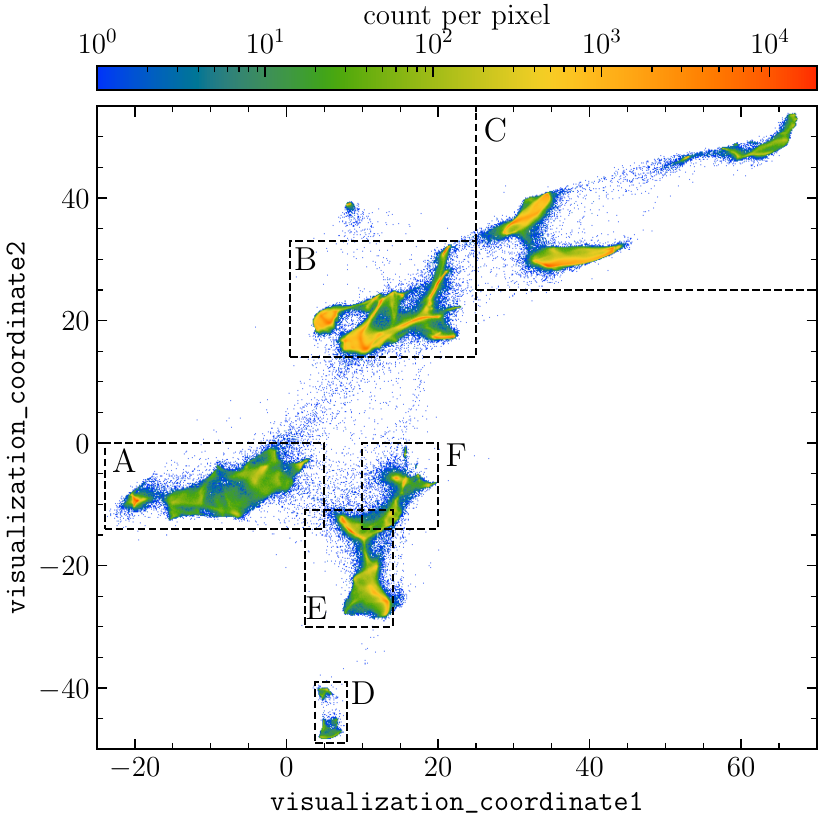}
  \caption{}\label{fig:density_bright}
\end{subfigure}\\[2pt]
\begin{subfigure}{\linewidth}
  \includegraphics[width=\linewidth]{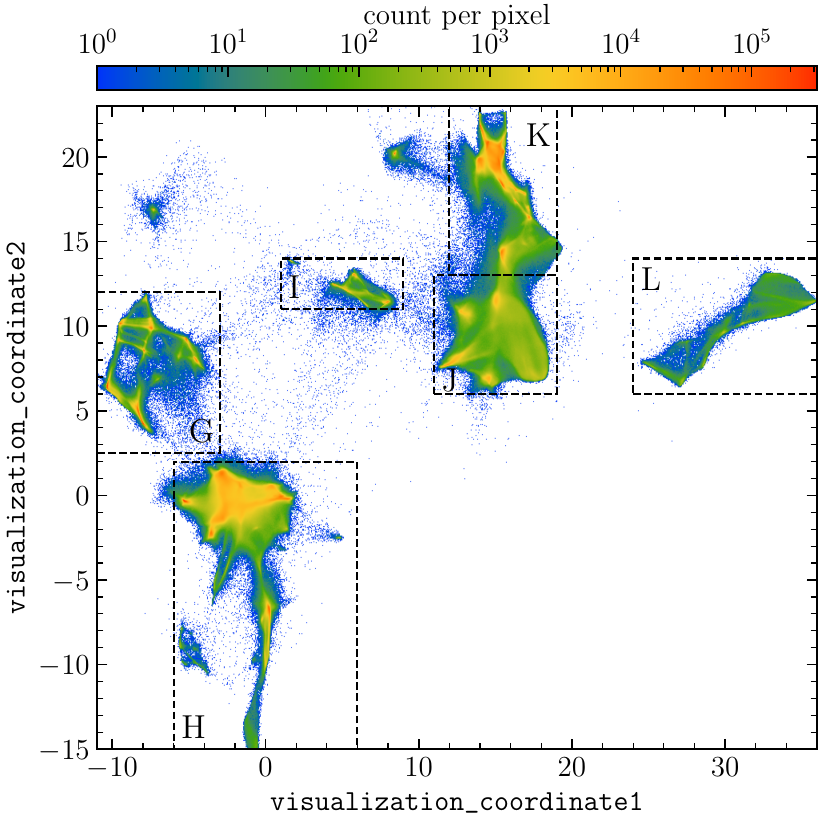}
  \caption{}\label{fig:density_faint}
\end{subfigure}
\caption{Two-dimensional projection of the latent space for the bright (\subref{fig:density_bright}) and faint (\subref{fig:density_faint}) regimes. The colour scale indicates source density on a logarithmic scale. Sources with a combined visualisation coordinate uncertainty above the 99th percentile have been excluded.
The labelled dashed rectangles mark the regions shown in Figs.~\ref{fig:atlas_bright} and \ref{fig:atlas_faint}, respectively.}
\label{fig:visualization}
\end{figure}

\begin{figure*}[t]
\centering
\includegraphics[width=0.99\textwidth]{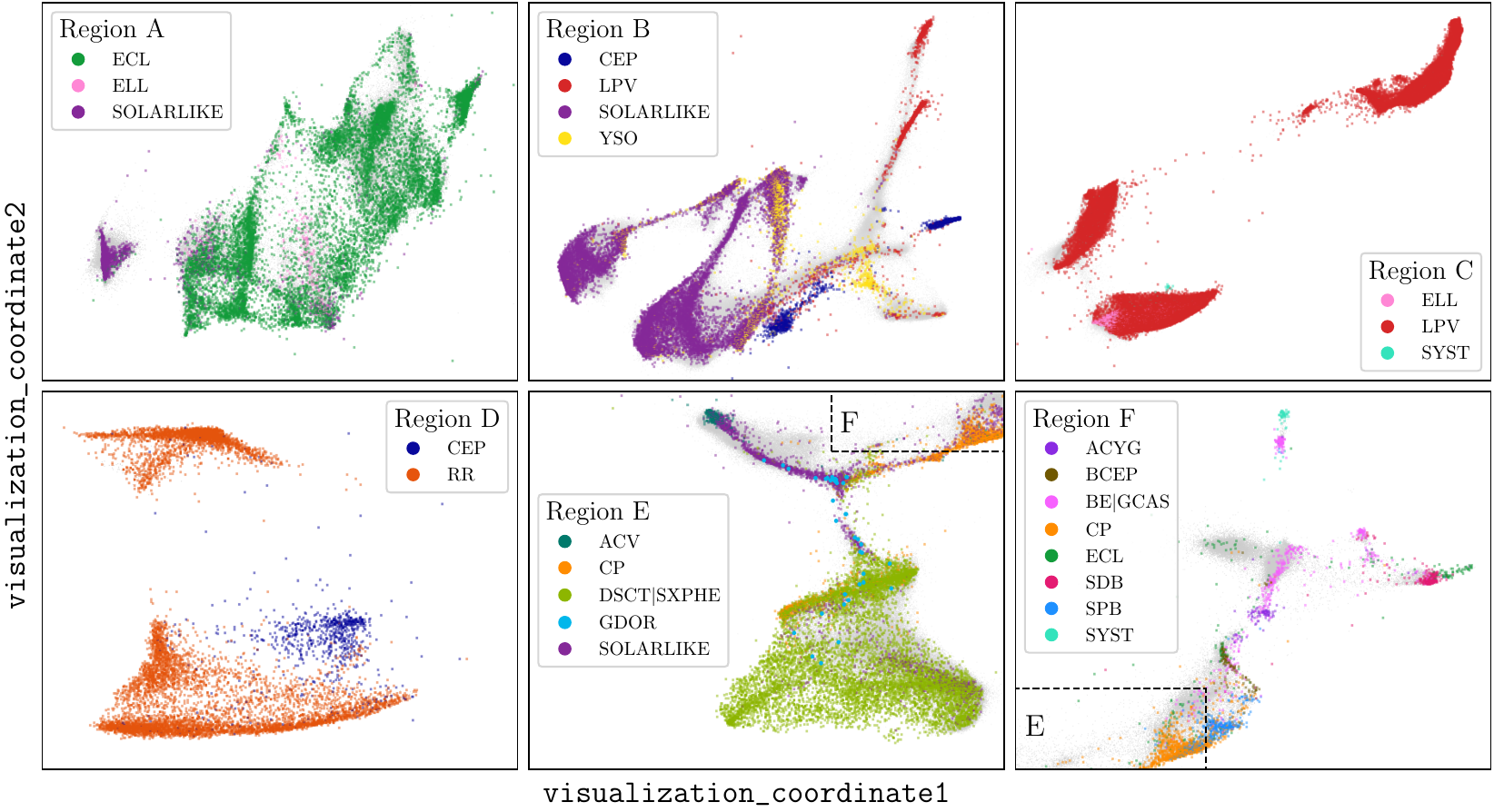}
\caption{Atlas of the visualisation space for the bright model. Each panel shows one of the regions marked by dashed rectangles in Fig.~\ref{fig:density_bright}. Grey shading gives the density of the full bright sample, coloured points are the sources with a reference label (Sect.~\ref{sec:classification}), and only the classes with a significant presence in a given region are drawn. Class colours are consistent across all panels.}
\label{fig:atlas_bright}
\end{figure*}

\begin{figure*}[t]
\centering
\includegraphics[width=0.99\textwidth]{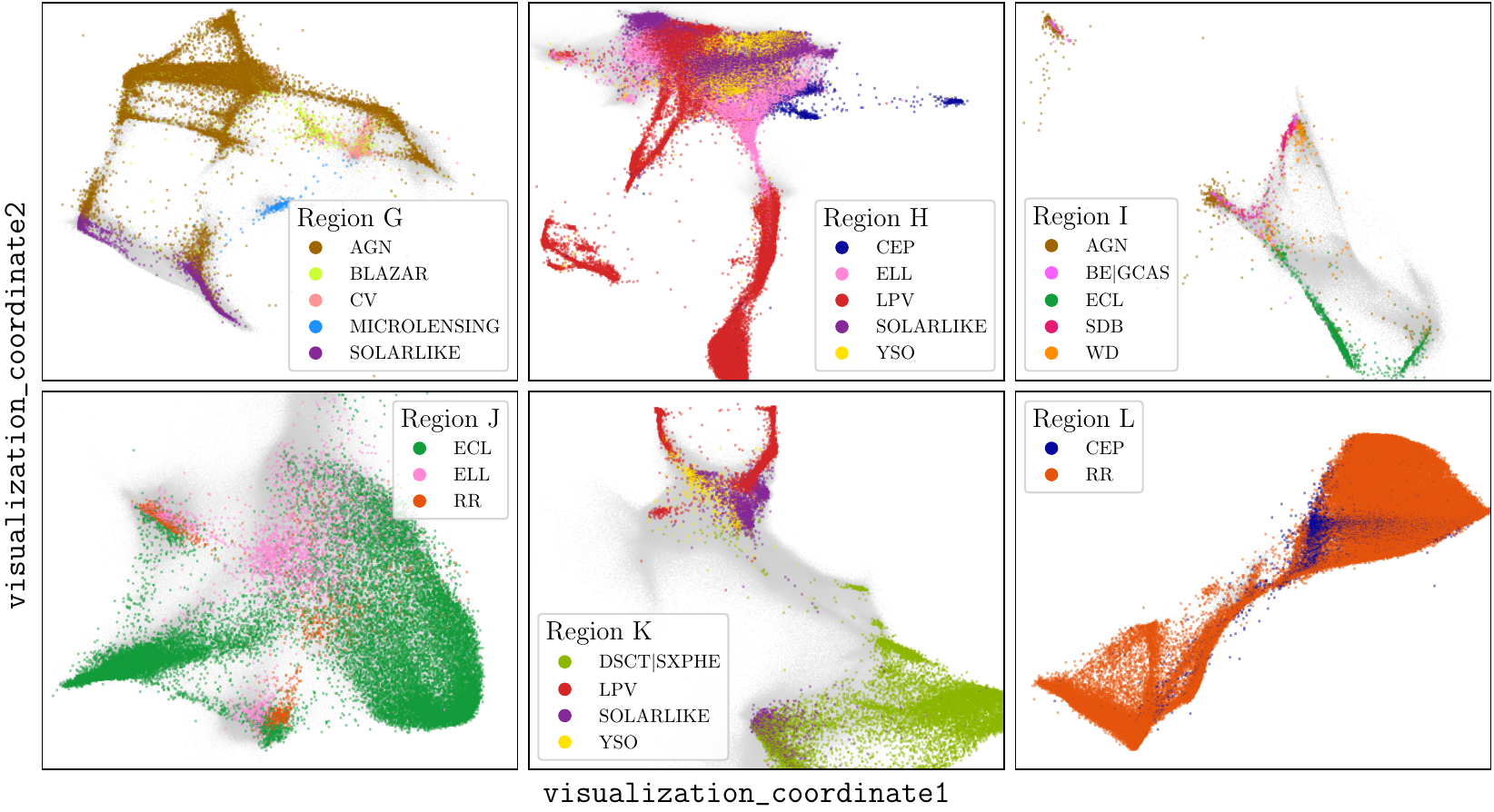}
\caption{As Fig.~\ref{fig:atlas_bright}, for the faint model. The regions are those marked in Fig.~\ref{fig:density_faint}. }
\label{fig:atlas_faint}
\end{figure*}

Having established that the visualisation coordinates preserve the neighbourhood structure of the main variability classes, we use them to chart the latent space. Figure~\ref{fig:visualization} shows the projections of both regimes, without the 1\% of sources with the largest combined visualisation uncertainty (above $13.31$ in the bright and $7.51$ in the faint model); Listing~\ref{lst:unsupervised_viz_query} gives the query for the bright data. Both projections are highly structured, with well-separated overdensities. Figures~\ref{fig:atlas_bright} and~\ref{fig:atlas_faint} show the regions marked in Fig.~\ref{fig:visualization}, with the sources with a reference label (Sect.~\ref{sec:classification}) coloured by class.

In the bright projection, each main class is concentrated in one region: ECL in A ($92\%$ of the labelled ECL), SOLARLIKE ($77\%$) and YSO ($86\%$) in B, LPV in C ($95\%$), RR in D ($99.5\%$) and DSCT\,|\,SXPHE in E ($97\%$).
Small groups of ELL and SYST appear among the LPVs of region C.
In region B the YSOs lie at the interface between SOLARLIKE and LPV, matching their confusion in Sect.~\ref{sec:vs_literature}. Two thirds of the Cepheids also lie in this region, apart from those of region D, which border the RR\,Lyrae. They are much redder ($BP-RP = 2.07 \pm 0.85$, mean and standard deviation, against $1.08 \pm 0.31$ in region D), consistent with stronger interstellar reddening.
The RR\,Lyrae of region D split into two structures, which correspond to types ab and c (Fig.~\ref{fig:sos_rrlyrae}).
In region E an arc of ACV, SOLARLIKE and CP sources lies above the DSCT\,|\,SXPHE structure, and the $38$ GDOR with a reference label lie on top of its SOLARLIKE sources.
Region F gathers the hot variables: BE\,|\,GCAS, with compact concentrations of $\alpha$\,Cygni stars (ACYG), SDB, BCEP and SPB at distinct locations, and a group of SYST whose variability is presumably dominated by the hot component.

The faint projection is organised in the same way. Region G holds the extragalactic variables, absent from the bright sample ($89\%$ of the AGN and of the BLAZAR), with CV and MICROLENSING at the interface with SOLARLIKE. Region H is the counterpart of region B, with SOLARLIKE and YSO above the LPVs, ELL at the interface and a compact cluster of Cepheids; it hosts the reddest sources of the faint sample. Region I gathers the compact and hot variables WD, SDB and BE\,|\,GCAS (each above $95\%$), and region J the ECL ($94\%$), with ELL embedded in them. Region K contains most of the DSCT\,|\,SXPHE and a mixture of SOLARLIKE and YSO bluer than that of region H, joined by an arm of sources with dominant frequencies near $12$~\dinv, a harmonic of the \gaia spin frequency (Sect.~\ref{sec:unlabeled}). In region L the RR\,Lyrae again split by pulsation mode (Fig.~\ref{fig:sos_rrlyrae}), but the Cepheids are embedded in their distribution rather than detached from it.

Overall, the latent spaces organise the classes into contiguous, astrophysically coherent territories, with overlaps localised at the interfaces expected from shared physical mechanisms.

\subsection{Location in the colour-magnitude diagram}
\label{sec:cmd}

To validate the structures seen in the visualisation space of Fig.~\ref{fig:visualization}, we examine where the sources fall in the colour-magnitude diagram (CMD), noting that the parallax, and hence the luminosity, was not available to the models at any stage. 

We concentrate on the non-radial pulsators because they are potential targets for asteroseismology \citep{Aerts2021}. 
The four classes considered here sample both mode types: pressure (p) modes dominate in BCEP and DSCT\,|\,SXPHE, gravity (g) modes in SPB and $\gamma$\,Doradus stars (GDOR; \citealt{Aerts2023}), while both these modes occur in observed hybrid pulsators \citep{hybrids2011}. 
For the classical radial pulsators in \gdr4 we refer the reader to \citet{DR4-DPACP-274},
\citet{DR4-DPACP-275} and \citet{DR4-DPACP-277}.
Unlike these radial pulsators, whose catalogues are close to complete, non-radial pulsators on the main sequence leave considerable room for new discoveries: within our selection we recover $1.7$ times as many DSCT\,|\,SXPHE candidates as there are \gdr4 labelled ones, and far more GDOR.

For each class we define one or more rectangular regions in the visualisation space covering the labelled sources of that class (Fig.~\ref{fig:atlas_bright}, panels E and F). Classes forming a single compact structure require one rectangle, while those with an elongated or branched morphology are covered by two or more. Inside these regions we retrieve every source, whether labelled or not. The regions are listed in Table~\ref{tab:boxes} and the query pattern is given in Listing~\ref{lst:boxes}.
These selections are deliberately simple and they are not expected to match a classifier trained on the full latent space. They are adopted here because they are directly expressible as an ADQL query on the published table and therefore reproducible by any user without a trained model. 
All retrievals are made after the scan-angle filter of Sec.~\ref{sec:spurious} and require $\varpi/\sigma_\varpi > 5$. Following \citet{DR3-DPACP-79}, we further require a period false-alarm probability (FAP) below $10^{-3}$ and a dominant frequency lying more than $0.05$~\dinv from a harmonic of the \gaia\ spin frequency, and we restrict each class to the frequency range in which its modes are expected: $5$--$25$~\dinv for DSCT\,|\,SXPHE, $3$--$8$~\dinv for BCEP, and $0.7$--$3.2$~\dinv for SPB and GDOR. 
Since the published FAP refers to the highest peak of the Lomb--Scargle periodogram (\texttt{ls\_frequency}), we also require this peak to coincide with the folding frequency (\texttt{hybrid\_frequency}) within the frequency resolution, $|f_{\rm hyb}-f_{\rm LS}|<1/T$ with $T\simeq2000$~d. 

\begin{figure}[t]
\centering
\includegraphics[width=0.49\textwidth]{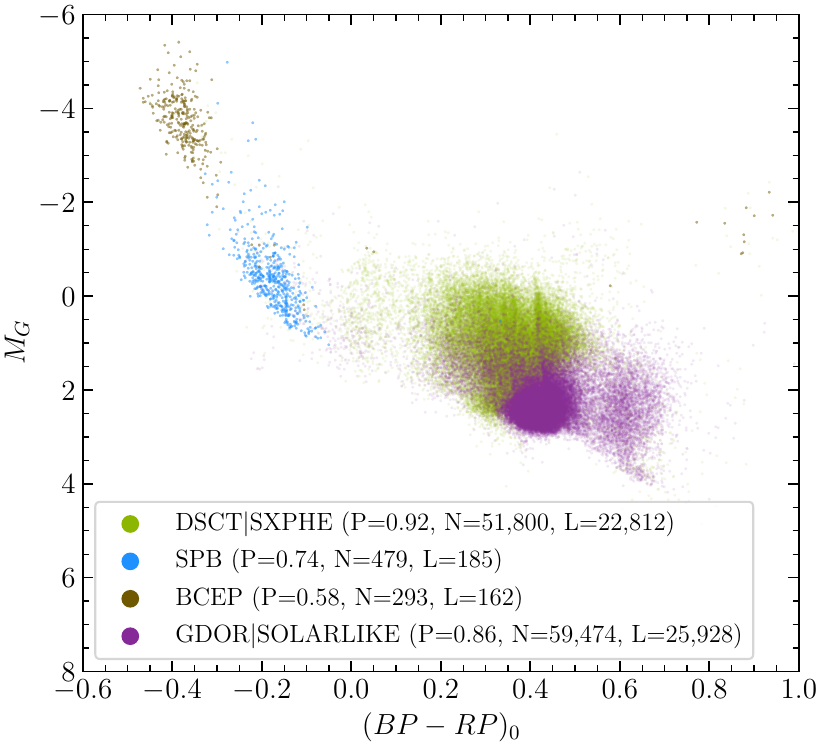}
\caption{
Colour-magnitude diagram of the non-radial pulsators retrieved from the visualisation space of the bright model using the regions defined in Table~\ref{tab:boxes} and coloured by class.
Absolute magnitudes use parallaxes and extinctions from the GSP-Phot pipeline \citep{DR4-DPACP-237}.
For each class the legend gives the purity $P$ measured on the sources with a reference label inside its selection regions, the total number $N$ of sources retrieved, and the number $L$ of those with that class as reference label or, outside the training set of the supervised classification, as best class. For the GDOR\,|\,SOLARLIKE selection, both labels count towards $P$ and $L$.
}
\label{fig:cmd}
\end{figure}

For each retrieved source we compute the absolute magnitude $M_G = G + 5\log_{10}\varpi - 10 - A_G$, with $\varpi$ in mas, and the dereddened colour $(BP-RP)_0 = (BP-RP) - E(BP-RP)$. The extinctions are derived from the BP/RP mean spectra by the GSP-Phot pipeline \citep{DR4-DPACP-237}, so the colours and extinctions share information with the model input, and the independent information is the luminosity from the parallax. Since extinction can only make stars fainter, the luminosity ordering of the classes holds without this correction, which only increases their separation. The result is shown in Fig.~\ref{fig:cmd}, where the legend gives the number $N$ of sources retrieved, the number $L$ of those with that class as reference label or, outside the training set of the SCP, as best class, and the purity $P$, the fraction of the sources with a reference label inside the selection that belong to the class. For the $\gamma$\,Dor selection both GDOR and SOLARLIKE labels are counted, since the supervised classes do not separate the two (see below). $P$ is therefore an optimistic bound on the purity of the retrieved sample.

In the CMD, the hot pulsators of the upper main sequence are cleanly separated. 
The BCEP candidates form a tight concentration at $(BP-RP)_0 \in [-0.5,-0.3]$, some three magnitudes brighter than the SPB candidates at $(BP-RP)_0 \in [-0.3,-0.05]$. 
On the lower main sequence, the DSCT\,|\,SXPHE locus sits at the intersection of the classical instability strip with the main sequence, but spills towards cooler and fainter positions, where the separation from the g-mode pulsators is intrinsically ambiguous. 
The purity is $0.92$ for DSCT\,|\,SXPHE, but lower for the small selections of hot pulsators, $0.74$ for SPB and $0.58$ for BCEP, and the completeness of the selections is limited by their geometry: of the sources with a reference label of each class, the rectangles recover $52$\% for DSCT\,|\,SXPHE but only $32$\% for BCEP and $23$\% for SPB. 
The median visualisation uncertainties of the selected sources ($0.05$--$0.31$) are small compared with the regions, except for BCEP, whose boundaries are therefore approximate; keeping only the sources with a probability above $0.5$ of lying inside the regions changes the purities by at most $0.015$. 
Of the sources in our parent sample, we recover $76$ of the $186$ $\beta$\,Cephei stars of \citet{Fritzewski2025} ($41$\%) and $7\,105$ of the $9956$ $\delta$\,Scuti stars identified from combined \gaia\ DR3 and TESS data by \citet{hey_aerts_2024} ($71$\%), both higher than the completeness measured against the reference labels.

The GDOR class requires separate treatment, and provides the clearest illustration of what a label-free representation adds. Only $38$ sources in our sample have GDOR as reference label, and the supervised classification assigns GDOR as the best class to only $208$, figures irreconcilable with the known census of g-mode pulsators on the lower main sequence \citep{DR3-DPACP-79, Aerts2023}. 
The cause lies in the label set rather than in the data, and is discussed by \citet{DR4-DPACP-255} and \citet{DR4-DPACP-258}: in the DR4 training set GDOR is outnumbered by SOLARLIKE by more than three orders of magnitude, and the two classes overlap in colour, amplitude and dominant frequency, so a one-versus-rest classifier operating at that prior assigns the majority label to most ambiguous cases. 
The size of the effect can be measured directly against an external sample. Of the $4931$ sources classified as genuine g-mode pulsators by \citet{hey_aerts_2024} that fall in our parent sample, the \gdr4 classifier labels only $21$ as GDOR, the majority being labelled as SOLARLIKE ($3054$, $62$\%) or left unlabelled ($1560$, $32$\%).
The rectangular regions in the visualisation space capture $3\,885$ of them ($79$\%), despite the crudeness of that selector. The regions were drawn on the distribution of the sources with GDOR as their best class, without using the stars of \citet{hey_aerts_2024}, so this recovery is an independent test. Since the comparison sample is not subject to the frequency cuts, this fraction is a lower limit: with the same cuts applied to it, the regions recover $3\,885$ of $4613$ stars ($84$\%).  
After a final cut at $(BP-RP)_0 < 0.55$, which corresponds to a median GSP-Phot $T_{\rm eff}$ of $6610$~K for the selected sources, these regions yield $54\,906$ GDOR candidates, the large majority of which carry a SOLARLIKE label in \gdr4.
Of these candidates, $5721$ have a TESS-based classification by \citet{hey_aerts_2024}: $74.8$\% are g-mode pulsators and $6.3$\% hybrid pulsators, while the contamination is dominated by rotational variables ($15.9$\%), with binaries and $\delta$\,Scuti stars making up $3.0$\%. These fractions apply to the stars in common with that catalogue, whose input sample was preselected as pulsator candidates, and are therefore not the purity of the whole selection.
For comparison, applying the same cuts, including the colour cut, to the sources labelled SOLARLIKE or GDOR in \gdr4 gives $33\,562$ sources. They contain $2878$ of the $4548$ g-mode pulsators of \citet{hey_aerts_2024} that pass these cuts ($63$\%, against $3837$ or $84$\% for the regions in the visualisation space), and rotational variables and binaries make up $26.6$\% of the classified stars in common (against $18.9$\%). Per selected source, the label-based selection contains more known g-mode pulsators ($8.6$\% against $7.0$\%), but $1291$ of those recovered in the visualisation space, $1153$ of them without a supervised label, cannot be reached through the labels.

\section{Conclusions}
\label{sec:conclusions}

We have presented the neural network framework behind \texttt{vari\_unsupervised}, a new \gdr4 product that provides an 18-dimensional latent representation, and a two-dimensional projection for more than 100 million variable source candidates. The framework compresses selected \gaia data products with dedicated autoencoders and fuses the resulting codes with a VaDE network. Two models were trained: \texttt{VADE\_BRIGHT}, which uses the \g band epoch photometry, the BP/RP and the RVS mean spectra, and \texttt{VADE\_FAINT}, which drops the RVS modality. 

The main result is that the synchronised photometric and spectroscopic coverage unique to \gaia, combined appropriately, carries enough information for the physical classes of variable sources to organise naturally, without labels.
Known classes occupy coherent neighbourhoods, the assignments agree closely with those of the supervised classification pipeline of \citet{DR4-DPACP-258}, and where the two disagree they do so along astrophysically meaningful axes. 
Structure is preserved below the level of the class label as well, the RR\,Lyrae pulsation modes being separated in the projection. 

The two published visualisation coordinates are sufficient for straightforward retrieval of the main classes: the non-radial pulsators recovered from simple rectangular selections fall in their expected loci in a CMD whose absolute magnitudes are computed from parallaxes, which were not available to the model. The same selections recover $79$\% of an external sample of $\gamma$\,Doradus stars identified from \gaia\ and TESS \citep{hey_aerts_2024}, a class the \gdr4 supervised classification largely assigns to the solar-like variables. In total the selections yield $54\,906$ $\gamma$\,Doradus and $51\,800$ $\delta$\,Scuti candidates in the bright sample alone, available for follow-up.

The most promising extensions of this work concern the input data. \gaia delivers more than the three products used here: epoch BP/RP spectra would turn the spectral channel from a static description into a time-dependent one, and per-CCD photometry would extend the description to shorter timescales than the FoV transits.
Astrometry would contribute differently: parallaxes add the luminosity that breaks degeneracies in variability behaviour, and excess noise flags unresolved binarity.
A methodology that handles missing modalities natively, rather than training a separate model per subset, would probably be required.

Several design choices are also worth revisiting. The split at median $G=15$\,mag is a piecewise approximation to a dependence that is in reality continuous, both for the availability of RVS and for the behaviour of the scan-angle statistics. 
A single model conditioned on magnitude would be more principled, at the cost of the clean separation between two independently usable latent spaces that the present design provides. The number of mixture components is a fixed hyperparameter, set to $50$ in both regimes and could instead be learned from data. Extending this analysis to secondary sources would enlarge the sample considerably, particularly in crowded regions, at the price of the more heterogeneous data quality. 

Beyond the unsupervised setting, the latent variables could serve directly as input features for a supervised classifier such as that of \citet{DR4-DPACP-258}, testing whether a representation learned without labels improves on the hand-designed features currently in use. The sparsely populated regions of the latent space, and the sources that fall far from any labelled neighbour, are also a natural starting point for novelty detection.

\begin{acknowledgements} 

PH, JDR and CA acknowledge support from the BELgian Federal Science Policy Office (BELSPO) for the provision of financial support in the framework of the PRODEX Programme of the European Space Agency (ESA) under contract number 4000151081. 
PH and CA acknowledge funding from the Research Foundation Flanders (FWO) under grant agreement G051626N.
CA and PH acknowledge financial support from the European Research Council (ERC) under the Horizon Europe programme (Synergy Grant agreement N°101071505: 4D-STAR).
While partially funded by the European Union, views and opinions expressed are however those of the author(s) only and do not necessarily reflect those of the European Union or the European Research Council. Neither the European Union nor the granting authority can be held responsible for them.
CA acknowledges financial support from the Flemish Government under the long-term structural Methusalem funding program by means of the project SOUL: Stellar evOlution in fUll gLory, grant METH/24/012 at KU Leuven. We are grateful to Ana N\'u\~nez for designing the class colour scheme used consistently across Figs.~\ref{fig:atlas_bright} and \ref{fig:atlas_faint}.

This work presents results from the European Space Agency (ESA) space mission \gaia. \gaia data are being processed by the \gaia Data Processing and Analysis Consortium (DPAC). Funding for the DPAC is provided by national institutions, in particular the institutions participating in the \gaia Multilateral Agreement (MLA). The \gaia mission website is \url{https://www.cosmos.esa.int/gaia}. The \gaia archive website is \url{https://archives.esac.esa.int/gaia}. The detailed list of acknowledgements for the \gaia mission and data processing can be found in \citet{DR4-DPACP-297} and at \url{https://gea.esac.esa.int/archive/documentation/GDR4/Miscellaneous/sec_acknowl}. Instructions for how to acknowledge the use of \gaia data are given at \url{https://www.cosmos.esa.int/web/gaia-users/credits}.
This work has made use of the Gaia DR4 training set for supervised classification of variable sources (ESA/Gaia DPAC/CU7; \citealt{DR4-DPACP-258}), available at \url{https://www.cosmos.esa.int/web/gaia/dr4-training-set-for-supervised-classification-of-variable-sources}. 
This work has made use of the Python package GaiaXPy, developed and maintained by members of the \gaia Data Processing and Analysis Consortium (DPAC) and in particular, Coordination Unit 5 (CU5), and the Data Processing Centre located at the Institute of Astronomy, Cambridge, UK (DPCI). 

\end{acknowledgements}

\bibliographystyle{aa} 
\bibliography{references,dpac,dr4-papers}

\begin{appendix}

\section{Supporting material}

\begin{figure}[t]
\centering
\includegraphics[width=0.49\textwidth]{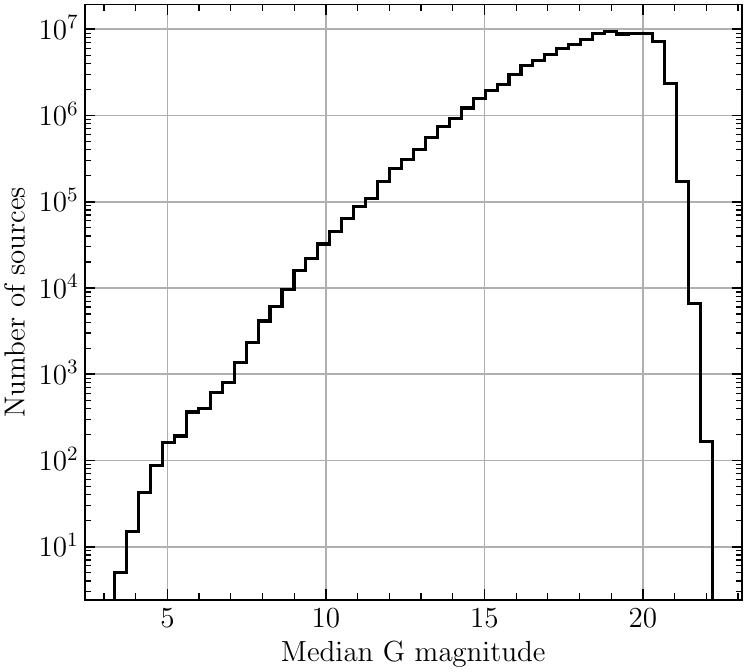}
\caption{Distribution of the median magnitude in the \g band of the primary-photometry sources classified as variable and having more than 40 epochs.}
\label{fig:mag_distribution}
\end{figure}

\begin{figure*}[t]
\centering
\includegraphics[width=0.99\textwidth]{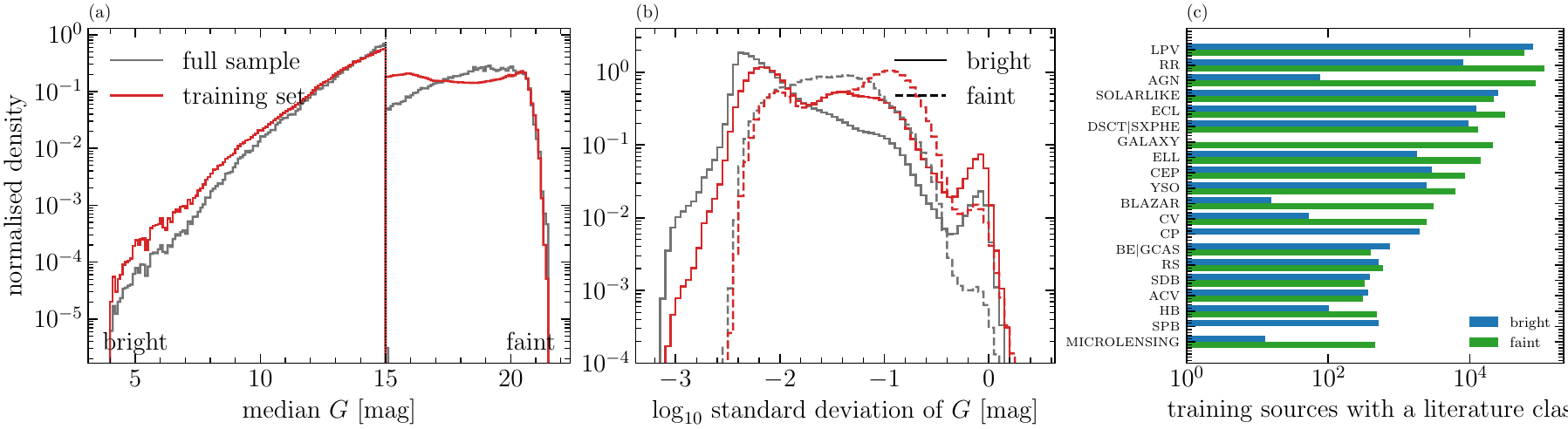}
\caption{Training sets of the bright and faint models compared with the full samples to which the models are applied. (a) Distribution of the median \g magnitude, normalised separately in each regime. (b) Distribution of the standard deviation of the \g light-curve, which includes the photometric noise. (c) Number of training sources per reference class, for the $9$\% (bright) and $6$\% (faint) of the training sources that belong to the training set of the supervised classification \citep{DR4-DPACP-258}; the 20 most numerous classes are shown, without the timescale classes L and S (Sect.~\ref{sec:vs_literature}).}
\label{fig:training_set}
\end{figure*}

\begin{figure*}[t]
    \centering
    \includegraphics[width=\textwidth]{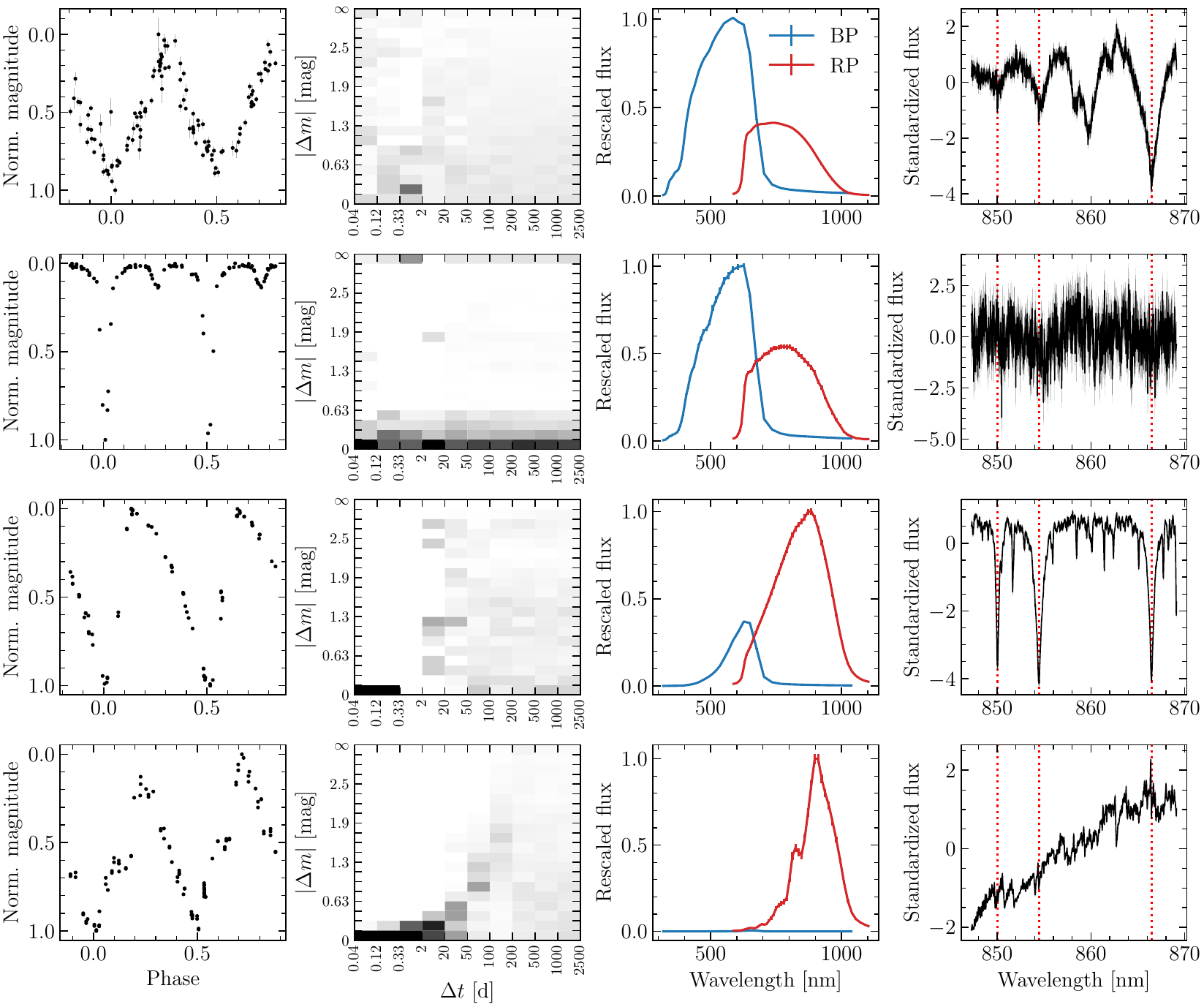}
    \caption{
        Preprocessed data used as input to the neural network, as described in Sec.~\ref{sec:data}.
        Each row corresponds to a different \gaia source from the bright sample. 
        The columns, from left to right, correspond to the folded light-curve, the \dmdt map, the BP/RP mean spectrum and the RVS mean spectrum (with dotted red lines indicating the \ion{Ca}{ii} triplet). 
        The BP/RP pseudo-wavelengths are converted to nm using the \texttt{GaiaXPy} package.
        The identifiers, \texttt{bp\_rp} colours and periods of these sources are (from top to bottom):
        (\texttt{425175790646298240},\,$-0.175$\,mag,\,$0.167$\,d); 
        (\texttt{1979365575645022208},\,$0.870$\,mag,\,$1.378$\,d); 
        (\texttt{5350288078310253184},\,$2.924$\,mag,\,$64.79$\,d); and 
        (\texttt{1978297571902277632},\,$5.315$\,mag,\,$504.4$\,d). 
        They are classified as $\beta$\,Cephei star (BCEP), eclipsing binary (ECL), Cepheid (CEP) and long-period variable (LPV), respectively. 
        The sources were selected to highlight the different patterns that the model has access to.
        For the BCEP source (row~1), the light-curve shows the
        characteristic short-period, near-sinusoidal pulsation and time-scale variability shows more structure in the first three $\Delta t$ bins. Its BP mean spectrum is relatively stronger than the RP and the RVS mean spectrum show very broad lines.
        For the ECL source (row~2) the deep primary eclipse translates into a  \dmdt map that is concentrated in the bottom and top rows and its RVS mean spectrum is considerably noisier.
        For the CEP source (row~3), the \dmdt map shows no variability at lower time-scales. The RP mean spectrum is relatively stronger than the BP counterpart, and the RVS mean spectrum shows the sharp lines.
        For the LPV source (row~4), the \dmdt map shows a variability increasing gradually from shorter to longer time-scales. The BP/RP spectrum is completely dominated by the RP band and the RVS mean spectrum shows a pronounced continuum slope.
    }
    \label{fig:nn_input_examples}
\end{figure*}

\begin{table}[t]
\centering
\caption{Variability classes used in Sect.~\ref{sec:vs_literature}, with the abbreviation used in the \gaia\ archive and the corresponding variability type, and the number of sources with a reference label for the bright ($N_{\rm b}$) and faint ($N_{\rm f}$) models, of which a quarter form the test set; a dash marks a class not used in that regime. For extended descriptions, see \citet{DR4-DPACP-258}.}
\label{tab:class_names}
\begin{DIFnomarkup}
\setlength{\tabcolsep}{4pt}
\begin{tabular}{l>{\raggedright\arraybackslash}p{2.9cm}r}
\toprule
Abbreviation & Variability type & $N_{\rm b}$\,/\,$N_{\rm f}$ \\
\midrule
ACV            & $\alpha^2$\,Canum Venaticorum stars & $361$\,/\,$306$ \\
AGN            & Active Galactic Nuclei & --\,/\,$80\,070$ \\
BCEP           & $\beta$\,Cephei stars & $127$\,/\,-- \\
BE\,|\,GCAS    & Be stars or $\gamma$\,Cassiopeiae stars & $733$\,/\,$554$ \\
BLAZAR         & Blazar & --\,/\,$2\,936$ \\
CEP            & Cepheids (classical and II) & $2\,823$\,/\,$10\,089$ \\
CP             & Chemically peculiar stars & $1\,836$\,/\,-- \\
CV             & Generic cataclysmic variables & --\,/\,$1\,821$ \\
DSCT\,|\,SXPHE & $\delta$\,Scuti or SX\,Phoenicis stars & $9\,527$\,/\,$13\,198$ \\
ECL            & Eclipsing binary systems & $12\,240$\,/\,$31\,403$ \\
ELL            & Ellipsoidal variables & $1\,652$\,/\,$13\,842$ \\
EP             & Exoplanetary transits & $239$\,/\,-- \\
GALAXY         & Galaxy & --\,/\,$3\,896$ \\
HB             & Heartbeat stars & --\,/\,$478$ \\
LPV            & Long-period variables & $75\,188$\,/\,$58\,014$ \\
MICROLENSING   & Microlensing event & --\,/\,$419$ \\
RR             & RR\,Lyrae stars & $8\,012$\,/\,$114\,682$ \\
RS             & RS\,Canum Venaticorum stars & $485$\,/\,$580$ \\
SDB            & Subdwarf B stars & $381$\,/\,$328$ \\
SOLARLIKE      & Solar-like variable stars & $23\,483$\,/\,$20\,007$ \\
SPB            & Slowly pulsating B stars & $467$\,/\,-- \\
SYST           & Symbiotic variables & $204$\,/\,-- \\
WD             & White dwarf & --\,/\,$288$ \\
WR             & Wolf-Rayet stars & $161$\,/\,-- \\
YSO            & Young stellar objects & $2\,308$\,/\,$6\,032$ \\
\bottomrule
\end{tabular}
\end{DIFnomarkup}
\end{table}

\begin{figure}[t]
\centering
\includegraphics[width=0.49\textwidth]{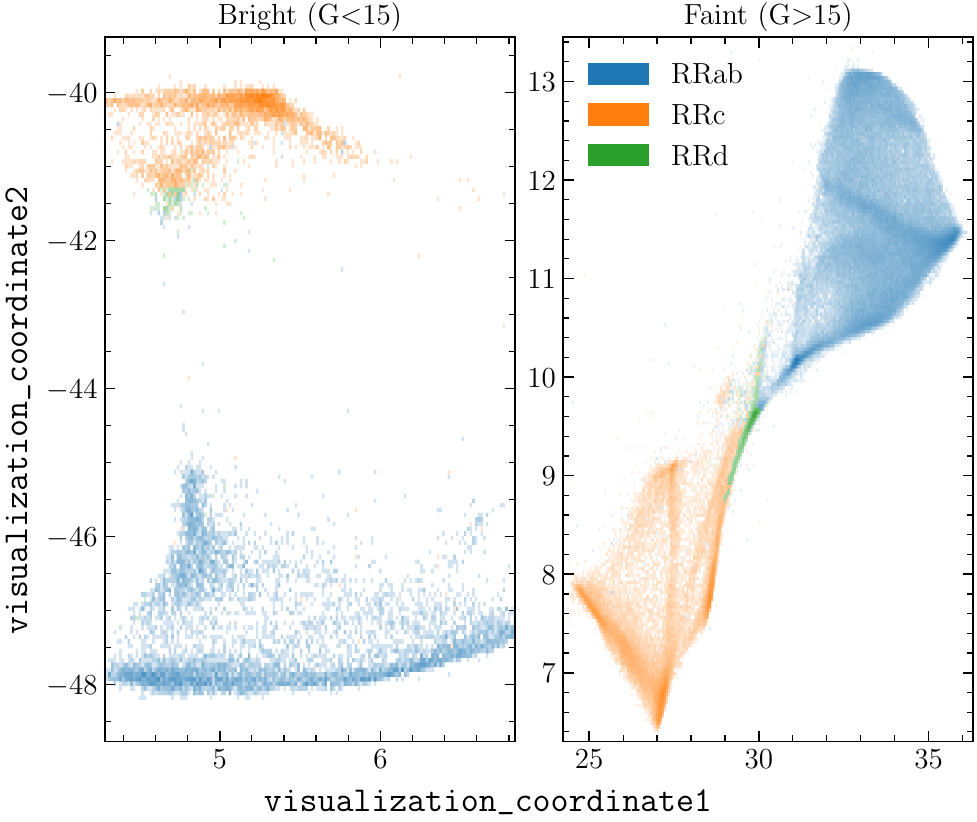}
\caption{RR~Lyrae in the visualisation space of the bright (left) and faint (right) models, binned into cells. Each cell is coloured by its pulsation type from the \texttt{vari\_rrlyrae} table. The fundamental-mode \texttt{RRab} and first-overtone \texttt{RRc} pulsators occupy well-separated regions, with the double-mode \texttt{RRd} bridging them.}
\label{fig:sos_rrlyrae}
\end{figure}

\begin{table}[t]
\centering
\caption{
Rectangular selection regions in the visualisation space of the bright model. The regions above the horizontal rule are those used for the non-radial pulsators of Fig.~\ref{fig:cmd}. Those below are provided for further classes
that are equally well localised in the visualisation space but are not analysed here. 
Coordinates refer to \texttt{visualization\_coordinate1} ($x$) and
\texttt{visualization\_coordinate2} ($y$). The median combined visualisation uncertainties of the sources selected in Sect.~\ref{sec:cmd} are $0.31$, $0.14$, $0.13$ and $0.05$ for DSCT$|$SXPHE, GDOR$|$SOLARLIKE, SPB and BCEP. See Listing~\ref{lst:boxes} for the
corresponding query.
}
\label{tab:boxes}
\begin{tabular}{lrrrr}
\hline
Type & $x_{\min}$ & $x_{\max}$ & $y_{\min}$ & $y_{\max}$ \\
\hline
DSCT$|$SXPHE & 7.00 & 13.00 & -28.00 & -24.00 \\
SOLARLIKE$|$GDOR & 9.45 & 10.95 & -19.50 & -14.50 \\
SOLARLIKE$|$GDOR & 8.50 & 9.50 & -15.50 & -14.50 \\
SOLARLIKE$|$GDOR & 8.00 & 8.50 & -14.50 & -13.50 \\
SPB & 14.10 & 14.70 & -12.70 & -12.10 \\
BCEP & 14.32 & 14.42 & -9.75 & -9.45 \\
BCEP & 14.35 & 14.45 & -9.95 & -9.75 \\
BCEP & 14.40 & 14.50 & -10.10 & -9.90 \\
BCEP & 14.50 & 14.60 & -10.20 & -10.00 \\
\hline
RR & 4.10 & 7.10 & -49.00 & -46.00 \\
RR & 4.50 & 5.50 & -46.00 & -44.00 \\
RR & 3.80 & 6.80 & -42.00 & -39.00 \\
CEP & 5.50 & 7.00 & -45.75 & -44.25 \\
CEP & 21.00 & 23.00 & 21.52 & 22.27 \\
CEP & 13.70 & 14.70 & 16.30 & 17.30 \\
SDB & 18.55 & 18.85 & -7.15 & -6.85 \\
ACYG & 15.02 & 15.38 & -8.38 & -8.02 \\

\hline
\end{tabular}
\end{table}

\section{Network architectures and training details}
\label{app:architecture}

This appendix specifies the networks summarised in Sec.~\ref{sec:architecture} and Fig.~\ref{fig:architecture}.

\subsection{Unimodal autoencoders}
\label{app:unimodal}
 
All four autoencoders are deterministic and project their input into a 16-dimensional latent space. For the folded light-curves and the BP/RP and RVS mean spectra, the reconstruction loss is the uncertainty-weighted mean squared error
\begin{equation}
\label{eq:rec}
\mathcal{L}_{\mathrm{rec}} = \left(\sum_{i=1}^{N} m_i\right)^{-1}\sum_{i=1}^{N} m_i \frac{\left(x_i - \hat{x}_i\right)^2}{\sigma_i^2},
\end{equation}
where  $\hat x_i$ is the reconstruction of the $i$-th element, $\sigma_i$ its reported uncertainty
propagated through the same normalisation as the data, and $m_i \in \{0,1\}$ the mask excluding flagged or missing elements (Sec.~\ref{sec:data}). The errors are treated as independent. For the BP/RP spectra, which are sampled from a continuous basis-function representation, the errors of neighbouring samples are correlated, so Eq.~(\ref{eq:rec}) only approximates their relative weight in the loss. The \dmdt maps carry no per-bin uncertainty and use an unweighted mean squared error over the valid bins. Throughout, MLP denotes a multi-layer perceptron, i.e.~a neural network with layers of fully connected neurons \citep{DeepLearningBook}. Residual blocks are pairs of fully connected layers whose input is added back to their output, which allows the block to learn a correction to its input rather than a full transformation and makes deeper networks easier to train \citep{Residual}.

\paragraph{Folded light-curves:}
The phase of each point in the light-curve is embedded with a six-harmonic Fourier series, i.e.~$\{\sin(2\pi k \phi), \cos(2\pi k \phi)\}_{k=1}^{6}$, and concatenated with its corresponding normalised magnitude \citep{2025A&A...701A.150H}. The encoder is a two-layer gated recurrent unit \citep[GRU;][]{GRU}, and its hidden states are aggregated by a learned attention mechanism and projected to the latent space by a two-layer MLP with GELU activation \citep{GELU}. 

The decoder predicts the magnitude at a single query phase from the latent code, and is evaluated at the observed phases during training so that the reconstruction can be compared with the data point by point. The query phase is Fourier embedded in the same way as the input phases, concatenated with the latent code, and passed through a two-layer MLP with a sigmoid output ($\sigma(x) = (1 + \exp(-x))^{-1}$), matching the $[0,1]$ range of the min--max normalised magnitudes. An auxiliary head predicts a single global variance, so that sources whose folded light-curves are intrinsically noisy or poorly phased are not penalised for being reproduced imprecisely.
 
\paragraph{\dmdt maps:}
The two-dimensional map is flattened, i.e.~its rows are concatenated into a single vector, and processed by a MLP encoder with two hidden residual blocks of dimension 128. The decoder is a three-layer MLP whose output is passed through a sigmoid to match the $[0,1]$ range of $P(\Delta m \mid \Delta t)$. Bins masked as invalid are excluded from the reconstruction loss.

\paragraph{BP/RP mean spectra:}
Separate one-dimensional convolutional encoders (two convolutional layers with batch normalisation and ReLU activations) process the BP and RP spectra independently. Their outputs are concatenated and mixed through a two layer MLP with GELU activation to produce the latent code. The decoder is a MLP that maps the latent code back to the concatenated BP and RP flux vectors through two hidden layers.

\paragraph{RVS mean spectra:}
A four-layer strided one-dimensional convolutional encoder with $8 \rightarrow 16 \rightarrow 32 \rightarrow 64$ filters, kernel size 5, stride 2, and ReLU activations compresses the spectrum. The resulting feature map is flattened and passed through a three-layer MLP with GELU activation. The decoder is a MLP network with two hidden residual blocks of dimension 128, reconstructing the standardised spectrum. Masked pixels are excluded from the reconstruction loss.

\subsection{The multimodal VaDE}
\label{app:vade}

Let $\mathbf{x}$ denote the concatenated input vector of Sec.~\ref{sec:stage2} (67 dimensions in the bright regime, 51 in the faint regime), $\mathbf{z} \in \mathbb{R}^{D}$ the latent variable, and $c \in \{1,\dots,K\}$ the discrete cluster assignment, with $D$ the dimensionality of the latent space and $K$ the number of clusters.
 
The encoder is a three-layer MLP with hidden dimensions $128 \rightarrow 128 \rightarrow 64$, layer normalisation \citep{LN} and GELU activations. It outputs the mean $\boldsymbol{\mu}_q$ and the log-variance $\log\boldsymbol{\sigma}^2_q$ of the diagonal Gaussian approximate posterior $q(\mathbf{z} \mid \mathbf{x})$. The decoder is a two-layer MLP ($64 \rightarrow 128$) that reconstructs $\mathbf{x}$. The generative model is
\begin{equation}
p(c) = \mathrm{Cat}(\boldsymbol{\pi}), \quad
p(\mathbf{z} \mid c) = \mathcal{N}\!\left(\boldsymbol{\mu}_c,\,
\mathrm{diag}(\boldsymbol{\sigma}^2_c)\right),
\end{equation}
where mixture weights $\boldsymbol{\pi}$, means $\boldsymbol{\mu}_c$ and variances $\boldsymbol{\sigma}^2_c$ are all learned jointly with the network weights. Both $\boldsymbol{\mu}_c$ and $\boldsymbol{\sigma}^2_c$ are $D$-dimensional vectors, so each component has a diagonal covariance with its own variance $\sigma^2_{c,j}$ in every latent dimension $j$.
The means $\boldsymbol{\mu}_c$ are initialised as $K=50$ directions spread as widely as possible on a sphere of radius 3, so that the mixture components start well separated rather than collapsed onto each other.

Following \citet{jiang2017}, the cluster responsibilities are
\begin{equation}
r_{ik} = p(c = k \mid \mathbf{x}_i) \propto
\pi_k \, \mathcal{N}\!\left(\mathbf{z}_i \mid \boldsymbol{\mu}_k,\,
\mathrm{diag}(\boldsymbol{\sigma}^2_k)\right),
\end{equation}
normalised over $k$, and the KL term of Eq.~(\ref{eq:loss}) reads
\begin{align}
\mathcal{L}_{\mathrm{KL}} =\;
& \frac{1}{2}\sum_{k=1}^{K} r_{k} \sum_{j=1}^{D}
  \left[ \log \sigma^2_{k,j}
       + \frac{\sigma^2_{q,j}}{\sigma^2_{k,j}}
       + \frac{(\mu_{q,j}-\mu_{k,j})^2}{\sigma^2_{k,j}} \right] \nonumber \\
& - \sum_{k=1}^{K} r_{k} \log \frac{\pi_k}{r_k}
  - \frac{1}{2}\sum_{j=1}^{D}\left(1 + \log \sigma^2_{q,j}\right),
\end{align}
where $j$ indexes the latent dimensions and the source index $i$ has been dropped for clarity. The reconstruction term is
\begin{equation}
\mathcal{L}_{\mathrm{rec}} = N \sum_{b} \frac{1}{w_b} \sum_{u \in b} \left(x_u - \hat{x}_u\right)^2 ,
\label{eq:vade_rec}
\end{equation}
where $b$ runs over the modality blocks of $\mathbf{x}$ (the stage-1 codes and the light-curve scalars), $w_b$ is the width of block $b$ and $N = \sum_b w_b$, so that each modality contributes equally regardless of its dimensionality.
 
\subsection{Optimisation}
\label{app:training}
 
Both stages use the RAdam optimiser \citep{liu2019radam} with an initial learning rate of $10^{-3}$ and a batch size of 128. The learning rate is halved whenever the validation loss has not improved for 10 consecutive epochs. Training runs for at most 1000 epochs and stops early if the validation loss has not improved for 20 consecutive epochs. Gradients are clipped to a maximum norm of 5.
 
\subsection{Visualisation network}
\label{app:umap}
 
The model used for visualisation is a residual encoder with three residual blocks, hidden dimension 128 and GELU activations. 
This model maps the 18-dimensional VaDE latent means to two dimensions by minimising the cross-entropy between the fuzzy neighbour graphs of the input and output spaces, i.e.~the attractive/repulsive UMAP loss given in Eq.~8 of \citet{SMG2020}, computed with 15 nearest neighbours.
Latent uncertainties for the visualisation coordinates are propagated by estimating the Jacobian of the parametric mapping at each VaDE latent mean with central finite differences. Their meaning and the accuracy of this linearisation are discussed in Appendix~\ref{app:unc_viz}.

\section{Calibration of the scan-angle filter} \label{app:spurious}

This appendix describes the construction of the filter summarised in Table~\ref{tab:rules}.

\begin{figure}[t]
\centering
\includegraphics[width=0.5\textwidth]{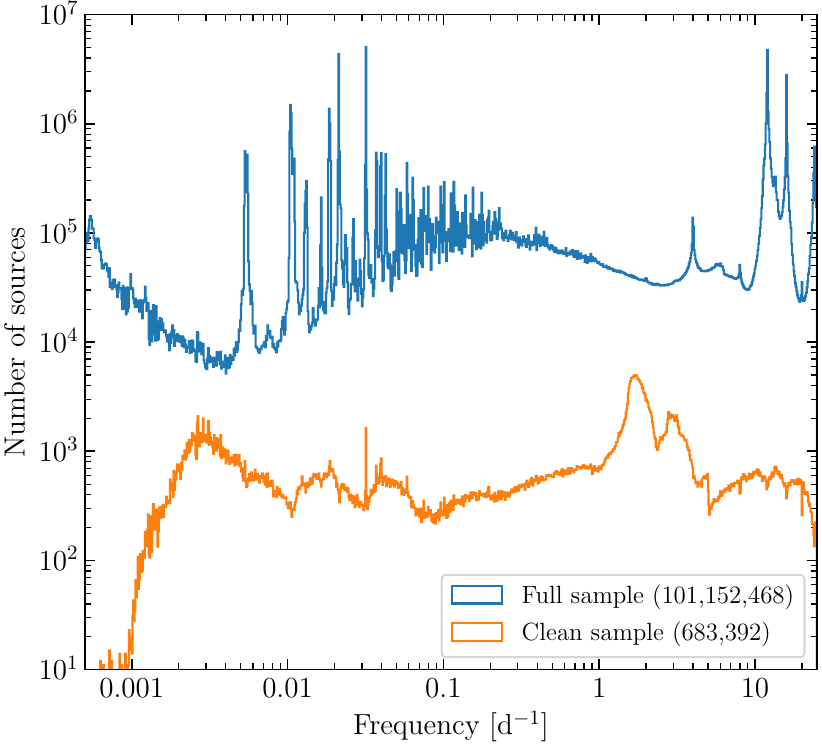}
\caption{Distribution of the dominant frequency from the hybrid periodogram. Blue: the full \texttt{vari\_unsupervised} sample. The comb of peaks between 0.005 and 0.1~\dinv  is partially caused by the scan-angle-dependent signals described by \citet{DR3-DPACP-164}. Orange: the subsample of sources whose \gaia period agrees with an external literature period to within 10\%, used as a clean reference for calibration of the filter.}
\label{fig:frequencies}
\end{figure}

\subsection{The spurious frequency comb}
\label{app:spurious_comb}
 
\citet{DR3-DPACP-164} show that the spurious periods $P$ satisfy
\begin{equation}
  \frac{365.25\,\mathrm{d}}{P} = m\,f_{\rm prec} + n ,
  \label{eq:comb}
\end{equation}
with $f_{\rm prec}=5.8$ cycles yr$^{-1}$ the precession frequency of the spin axis ($\simeq63$~d) and $m,n$ small integers. We restrict $m\in[0,4]$ and $n\in[-2,5]$, yielding 37 distinct periods spanning $P=13.0$--$365.2$~d, reproducing the peaks annotated by \citet{DR3-DPACP-164}. Around each of the spurious periods we define a band of half-width $\tau=0.45/T=2.25\times10^{-4}$~\dinv, where $T\simeq2000$~d is the observational time span, narrow enough so that neighbouring bands do not overlap. 
 
For each band we measure the number of sources in excess of a smooth background, estimated as a median-filtered profile of the frequency histogram, and define its \emph{purity} as the ratio of that excess to the total number of sources in the band. We retain the 16 bands with purity $\geq0.5$ (red dotted lines in Figs.~\ref{fig:filter_bright} and~\ref{fig:filter_faint}).

Equation~\ref{eq:comb} with small integers terminates at $P=13$~d. In our DR4 sample the comb nevertheless persists to at least $0.2$~\dinv ($P\geq5$~d), at periods that would require integers an order of magnitude larger and therefore lie outside the published description.  We do not attempt to model this extension, and it is not used in the labelling.

The second artefact family visible in Fig.~\ref{fig:frequencies}, the harmonics of the $4$~\dinv spin frequency, is likewise excluded from the labelling. It is not described by Eq.~\ref{eq:comb} and its origin is different: the spectral window of the sampling is reproduced when the mean of the time series is poorly estimated, or when a long-term trend is present. The former is a genuine artefact, whereas the latter may accompany real low-frequency variability. Keeping this family out of the training labels leaves it available as an independent check on the filter.

\subsection{Training classes and classifier}
\label{app:spurious_clf}

Sources whose period is unconfirmed and lies within $\tau$ of a spurious period form the spurious class, each weighted by the purity of its band. The clean class comprises sources whose \gaia\ period agrees with an external literature period to within 10\%. Both classes are restricted to the frequency interval spanned by the comb, and the spurious class is subsampled to four times the size of the clean one. 

The classifier is a decision tree of depth three, trained separately per brightness regime on \texttt{phot\_g\_scanangle\_sig24}, \texttt{phot\_g\_scanangle\_ampl24\_over\_error}, \texttt{astro\_scanangle\_sig35}, \texttt{phot\_g\_corr\_ipd} and \texttt{phot\_g\_corr\_exf} and the absolute value of \texttt{astro\_circ\_scanangle\_freq\_offset}. Following the \gdr4 documentation, the significances are published only where they exceed unity, so a null indicates a value below that floor and is set to it. All statistics are used in native units and the thresholds of Table~\ref{tab:rules} may be read directly.

A decision tree sorts sources into groups, each characterised by the fraction of spurious sources it contains. We flag the groups with the highest such fractions, adding them in order until the fraction of clean sources removed would exceed 5\%. Each group corresponds to a simple range of scan-angle statistics, so the resulting selection reduces to the explicit conditions of Table~\ref{tab:rules}. We verified that these conditions reproduce the classifier's selection source by source. We expect the ideal threshold to vary continuously with magnitude, the split at $G=15$ is a piecewise approximation to this dependence.

Besides what is mentioned in Sec.~\ref{sec:spurious}, two features of the outcome are worth noting. First, the correlation statistics \texttt{phot\_g\_corr\_ipd} and \texttt{phot\_g\_corr\_exf}, for which \citet{DR3-DPACP-164} recommend cuts, were available to the classifier but are not selected: once \texttt{sig24} is known they add no further discrimination against the comb, although they may remain informative for other families of artefacts. Second, because the significances increase with the number of transits, and hence with brightness, the ideal threshold varies continuously with magnitude. The split at median $G=15$ is a deliberate piecewise approximation to this dependence, chosen for simplicity of application.

\subsection{Effects in the latent space}

\begin{figure}[t]
\centering
\begin{subfigure}{0.49\textwidth}
  \centering
  \includegraphics[width=\linewidth]{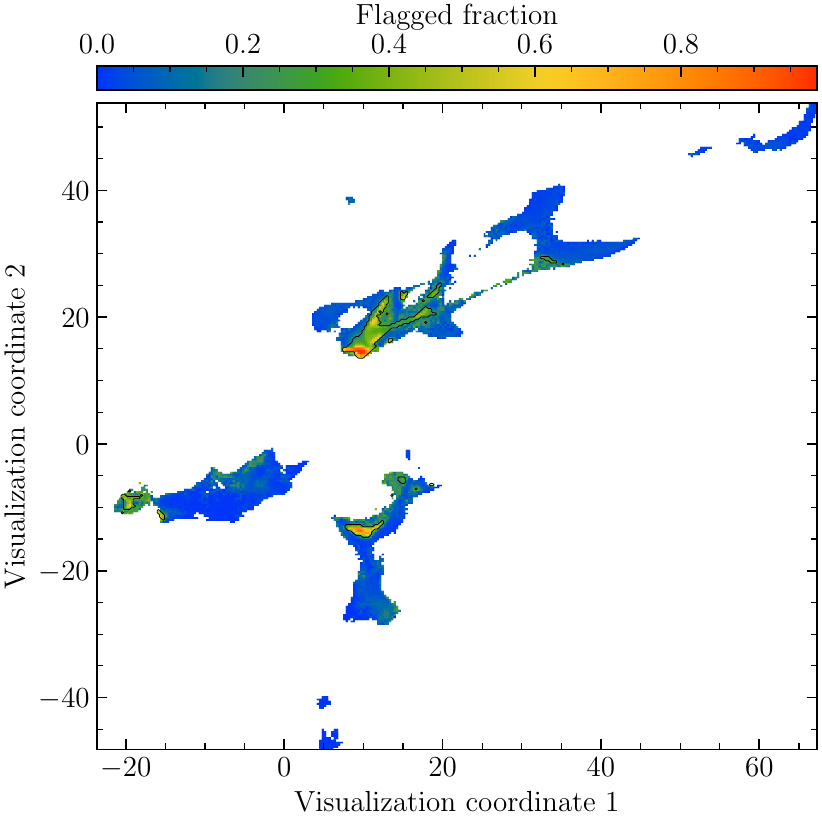}
  \caption{}\label{fig:app_latent_bright}
\end{subfigure}
\hfill
\begin{subfigure}{0.49\textwidth}
  \centering
  \includegraphics[width=\linewidth]{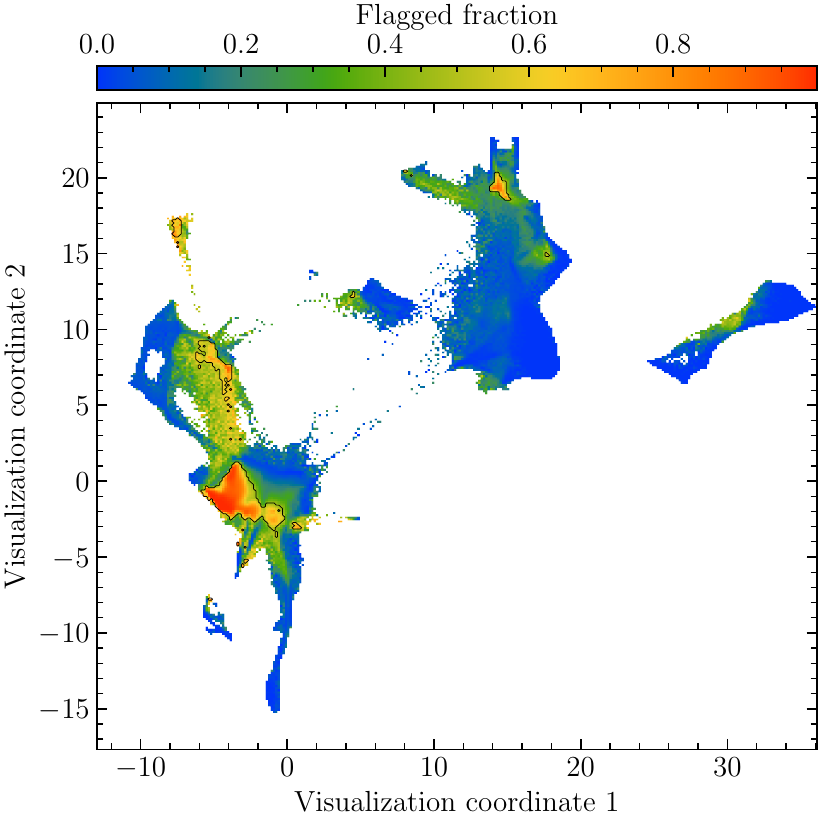}
  \caption{}\label{fig:app_latent_faint}
\end{subfigure}
\caption{Fraction of sources flagged as spurious across the latent space, before filtering, for the bright (\subref{fig:app_latent_bright}) and faint (\subref{fig:app_latent_faint}) samples. Contours mark the contiguous regions in which the flagged fraction exceeds the global rate. Pixels containing fewer than 20 sources are left blank. In both regimes the flagged sources are confined to a small number of compact regions rather than distributed across the manifold. }
\label{fig:app_latent}
\end{figure}

Fig.~\ref{fig:app_latent} shows where the flagged sources fall in the latent space. They are not scattered across the manifold: the regions significantly enriched with spurious sources occupy only 9\% and 7\% of the populated latent area in the bright and faint samples respectively, yet contain 75\% and 78\% of all flagged sources. The most enriched regions exceed a local fraction of 0.99 and would be recognisable as artefacts by clustering of the latent space. At least a quarter of the flagged sources, however, lie in regions where genuine variables predominate. A selection based on latent-space position cannot separate the two. This justifies filtering the flagged sources a priori, despite their number.

\subsection{Flagged fraction per variability type}
\label{app:spurious_classes}

\begin{figure}[t]
\centering
\includegraphics[width=0.45\textwidth]{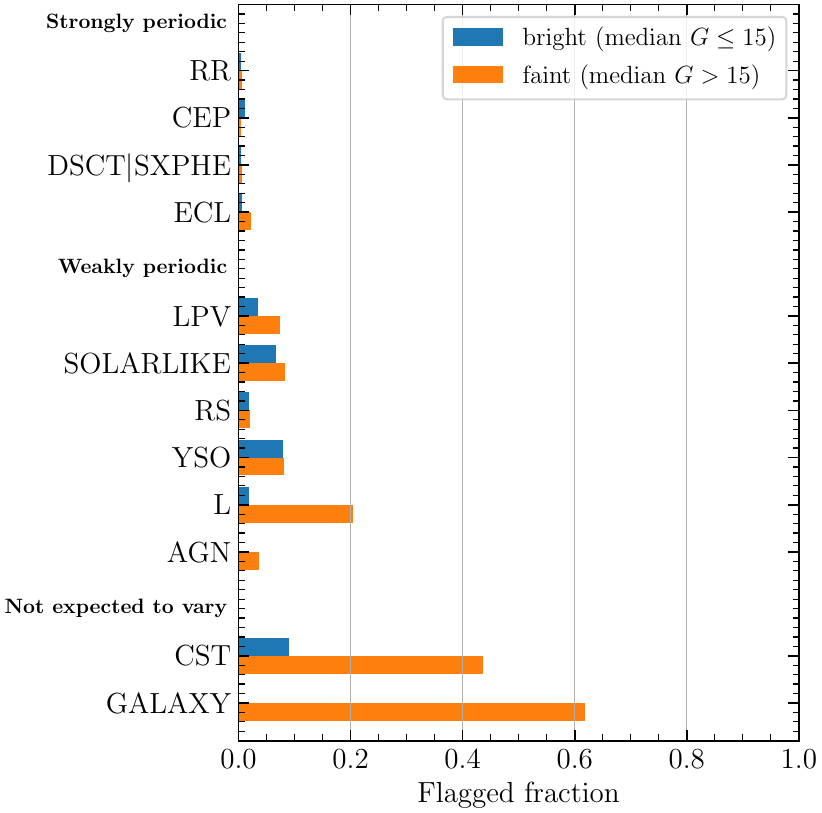}
\caption{Fraction of sources flagged by the scan-angle filter for each variability type of the literature cross-match, in the bright and faint regimes, using only sources that could not have entered the training of the filter. CST denotes sources catalogued as constant. AGN and GALAXY are absent from the bright regime.}
\label{fig:spurious_by_class}
\end{figure}

The filter is calibrated on sources whose \gaia\ period agrees with the literature period, mostly large-amplitude periodic variables. To test its effect on other variables, we computed the fraction flagged for each catalogued type of our literature cross-match (Fig.~\ref{fig:spurious_by_class}), using the abbreviations of Table~\ref{tab:class_names} where possible. To keep the test independent of the calibration, we excluded every source that could have entered the training of the decision tree (Sect.~\ref{app:spurious_clf}): sources whose literature period agrees with the \gaia\ period within the training frequency interval, and sources without a confirmed period whose frequency lies within $\tau$ of a comb frequency. This removes $21$\% and $11$\% of the classified sources in the bright and faint regimes. Of the remaining variables, excluding the constant sources and the galaxies, $4.5$\% are flagged in both regimes.

Strongly periodic variables are rarely flagged: at most $2.2$\% of the RR\,Lyrae stars, Cepheids, $\delta$\,Scuti stars and eclipsing binaries in either regime. Weakly periodic and irregular variables are flagged more often: $2$--$4$\% of RS and AGN, $3$--$8$\% of LPVs, SOLARLIKE variables and YSOs, and $20$\% of the slow irregular variables (L) in the faint regime. Sources not expected to be photometrically variable are flagged most: $44$\% of those classified as constant (CST) in the literature catalogues of the cross-match \citep{DR3-DPACP-177} and $62$\% of the galaxies in the faint regime. Since the excluded sources include those at the comb frequencies, these fractions are lower than for the full cross-match.

The filter thus also removes some catalogued variables, mostly faint, weakly periodic or irregular ones, whose periodogram can be dominated by scan-angle-dependent signals even when the source is genuinely variable. Misidentifications and automated classifications in the cross-match may make these fractions overestimate the loss of genuine variables. All flagged sources remain in the \texttt{vari\_unsupervised} table.

\section{Classifier settings and classification metrics}
\label{app:metrics}

The hyperparameters of the classifiers of Sect.~\ref{sec:vs_literature} were selected by stratified five-fold cross-validation on the fitting set, optimising the macro-averaged $F_1$ score defined below. For the KNN on the latent coordinates we searched all combinations of the number of neighbours $k$ from $5$ to $50$, uniform or inverse-distance weights, and the Euclidean or cosine distance. The selected classifiers use $k = 5$, inverse-distance weights and the Euclidean distance in both regimes. The KNN on the visualisation coordinates was searched over the same $k$ and weights with the Euclidean distance. For each XGBoost classifier we sampled $50$ sets of hyperparameters with the default sampler of Optuna, over the number of trees ($100$--$800$), the maximum depth ($3$--$10$), the learning rate ($10^{-3}$--$0.3$), the row and column subsampling fractions ($0.6$--$1$), the minimum child weight ($1$--$10$), and the $L_2$ and $L_1$ regularisation weights ($10^{-3}$--$10$).

For a problem with $K$ classes, let $TP_k$, $FP_k$, and $FN_k$ denote the number of true positives, false positives, and false negatives for class $k$, and let $n_k$ be its support, i.e.~the number of examples truly belonging to class $k$, with $N=\sum_k n_k$. The per-class precision, recall, and $F_1$ score are
\begin{equation}
P_k = \frac{TP_k}{TP_k+FP_k}, \qquad
R_k = \frac{TP_k}{TP_k+FN_k},
\end{equation}
where precision measures the fraction of objects assigned to class $k$ that truly belong to it, while recall measures the fraction of objects truly belonging to class $k$ that are recovered as such. The per-class $F_1$ score is their harmonic mean,
\begin{equation}
F_{1,k} = 2\,\frac{P_k\,R_k}{P_k+R_k} = \frac{2\, TP_k}{2\, TP_k + FP_k + FN_k}.
\end{equation}

The two summary statistics quoted in the text are the macro and the
support-weighted averages of $F_{1,k}$,
\begin{equation}
F_1^{\rm macro} = \frac{1}{K}\sum_{k=1}^{K} F_{1,k},
\qquad
F_1^{\rm wt} = \frac{1}{N}\sum_{k=1}^{K} n_k\,F_{1,k}.
\end{equation}

The macro average gives the same weight to every class regardless of its population, and is therefore sensitive to the performance on the rarest classes. The weighted average is instead dominated by the most populous classes and is closer to the overall fraction of correctly classified objects.

\section{Latent and visualisation uncertainties} \label{app:uncertainties}

The \texttt{vari\_unsupervised} table gives, for every source, an uncertainty for each latent coordinate (\texttt{latent\_coordinates\_error}) and for each visualisation coordinate. This appendix describes what these uncertainties represent, how they compare with the effect of the measurement errors, and how the linearised uncertainties of the visualisation coordinates behave.

\subsection{What the latent uncertainties represent}
\label{app:unc_latent}

The latent uncertainty $\sigma_{q,j}$ is the standard deviation, in latent dimension $j$, of the approximate posterior $q(\mathbf{z}\mid\mathbf{x})$ returned by the VaDE encoder (Appendix~\ref{app:vade}). It is not obtained by propagating the measurement errors, which enter only as weights in the loss of the stage-1 autoencoders (Eq.~\ref{eq:rec}).

Dividing Eq.~(\ref{eq:loss}) by $\beta$ turns the reconstruction term of Eq.~(\ref{eq:vade_rec}) into the negative log-likelihood of a Gaussian with a fixed noise $s_b = [\beta\,w_b/(2N)]^{1/2}$ on every element of block $b$, the same for all sources: $0.17$ (bright) and $0.18$ (faint) for each stage-1 code, and $0.07$ and $0.08$ for the light-curve scalars. Linearising the decoder around $\bmu_q$, the diagonal Gaussian that minimises Eq.~(\ref{eq:loss}) has
\begin{equation}
\sigma_{q,j}^{-2} = \sum_{u} \frac{J_{uj}^2}{s_{b(u)}^2} + \sum_{k=1}^{K} r_k\,\sigma_{k,j}^{-2},
\label{eq:laplace}
\end{equation}
with $J_{uj} = \partial \hat{x}_u / \partial z_j$ the Jacobian of the decoder at $\bmu_q$, and $r_k$ and $\sigma_{k,j}$ the responsibilities and widths of the mixture components. This expression reproduces the published $\sigma_q$ to within 1\,\% in both models, and $s_b$ is close to the actual reconstruction error of the model (the root-mean-square residuals are 0.6--1.3 times $s_b$).

The latent uncertainty is therefore a property of the model around a source rather than of its data: it is the resolution of the latent space at that position, in the sense that shifting $\bmu_q$ by $1\sigma_{q,j}$ changes the decoded input by about the typical reconstruction error. The decoder dominates Eq.~(\ref{eq:laplace}) in the active dimensions (the prior contributes 15--22\,\% of the precision), so $\sigma_q$ scales approximately as $\sqrt\beta$. It depends little on magnitude, changing by 4.5\,\% between $G = 11.4$ and $14.9$\,mag and by 10\,\% between $G = 15.8$ and $20.5$\,mag, and it does not indicate how well an individual source is reconstructed. In the inactive dimensions (1, 5 and 14 in the bright model; 4, 12, 14 and 17 in the faint model) the posterior is the same for all sources, so these dimensions carry no information.

\subsection{Propagation of the measurement errors}
\label{app:unc_mc}

We drew 100 realisations of the inputs of 424 bright and 281 faint sources, stratified in median \g and excluding those flagged by the scan-angle filter, perturbing each \g epoch, BP/RP flux and RVS pixel with Gaussian noise of its reported uncertainty, and passed them through the full preprocessing and both stages of the model. The standard deviation $s_{\rm MC}$ of the resulting latent means is a parametric-bootstrap estimate of the scatter expected from repeated observations.

\begin{figure}[t]
\centering
\includegraphics[width=0.49\textwidth]{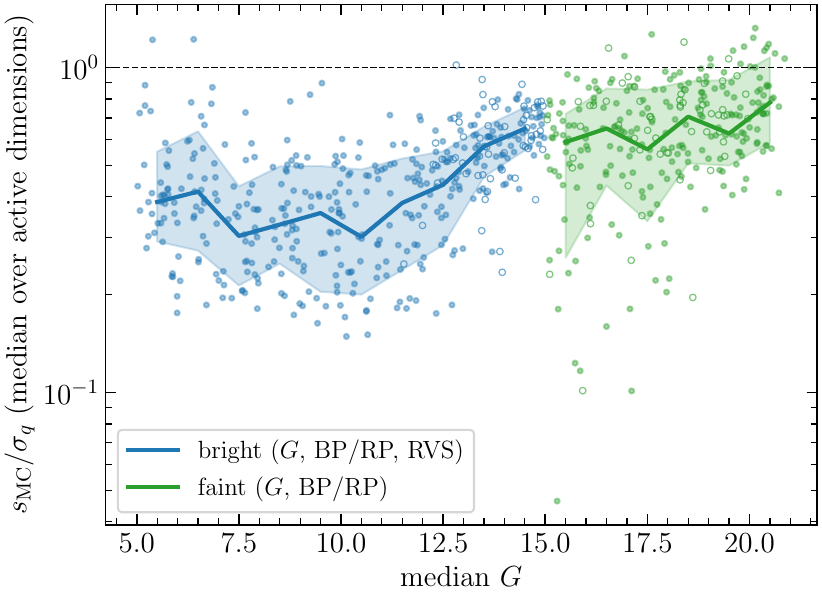}
\caption{Scatter of the latent means over 100 realisations of the inputs, redrawn within their measurement errors, relative to the published latent uncertainty $\sigma_q$ (median over the active dimensions), as a function of median \g for the bright (blue) and faint (green) models. Lines and bands give the median and 16th--84th percentiles per magnitude bin.}
\label{fig:unc_mc}
\end{figure}

The median ratio $s_{\rm MC}/\sigma_q$ over the active dimensions is 0.43 for the bright and 0.65 for the faint sample, increasing towards fainter magnitudes (Fig.~\ref{fig:unc_mc}); it exceeds unity for 3 bright and 19 faint sources. The ratio varies between dimensions, however: its maximum over the active dimensions has a median of 0.89 (bright) and 1.50 (faint), and at least one active dimension has $s_{\rm MC} > \sigma_q$ in 38\,\% of the bright and 85\,\% of the faint sources. The light-curve dominates the scatter at all magnitudes, with the RVS spectrum contributing comparably at $G \simeq 14$. In the visualisation plane the scatter is a median 0.32 (bright) and 0.57 (faint) of the published uncertainties. The published latent uncertainties thus exceed the effect of the measurement errors in most dimensions, but not in all: for faint sources in particular, the measurement errors move the latent mean by more than $\sigma_q$ in some dimensions.

\subsection{Visualisation uncertainties}
\label{app:unc_viz}

\begin{figure}[t]
\centering
\begin{subfigure}{0.49\textwidth}
  \centering
  \includegraphics[width=\linewidth]{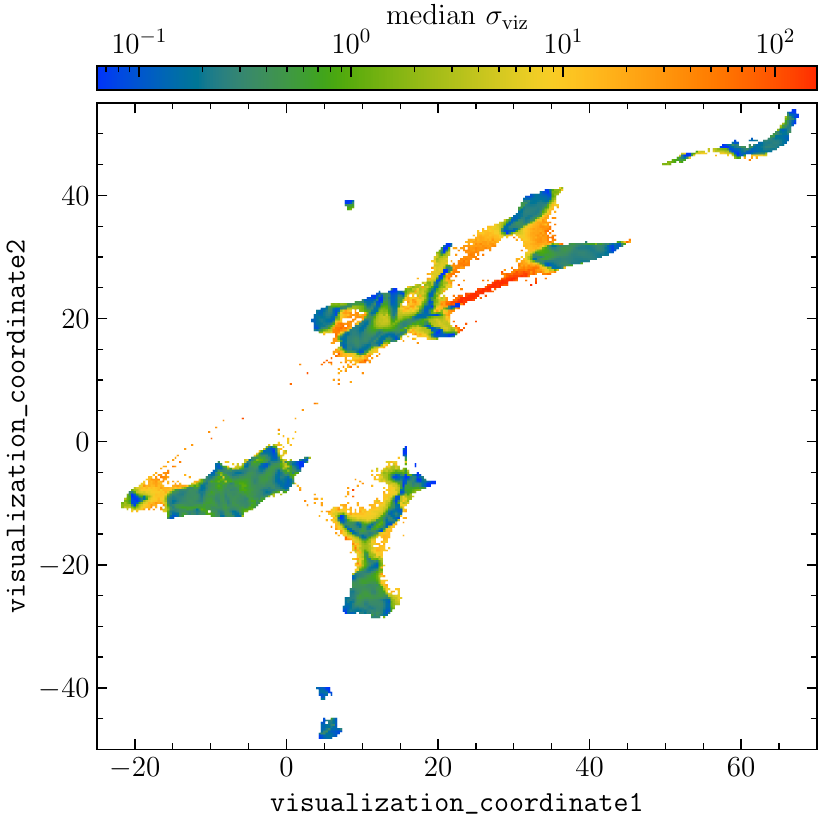}
  \caption{}\label{fig:viz_err_map_bright}
\end{subfigure}
\hfill
\begin{subfigure}{0.49\textwidth}
  \centering
  \includegraphics[width=\linewidth]{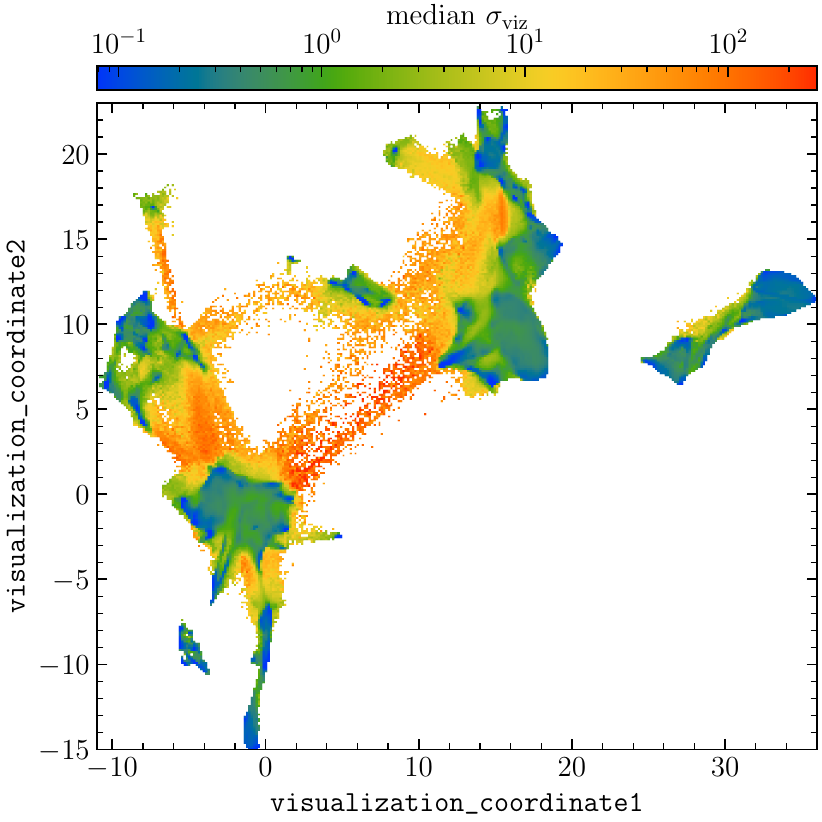}
  \caption{}\label{fig:viz_err_map_faint}
\end{subfigure}
\caption{Median uncertainty of the visualisation coordinates, $\sigma_{\rm viz} = (\sigma_{{\rm viz},1}^2 + \sigma_{{\rm viz},2}^2)^{1/2}$, per pixel of the visualisation plane, for the bright (\subref{fig:viz_err_map_bright}) and faint (\subref{fig:viz_err_map_faint}) samples. Pixels containing fewer than 10 sources are left blank.}
\label{fig:viz_err_map}
\end{figure}

The visualisation uncertainties are computed by linearising the mapping around the latent mean (Appendix~\ref{app:umap}), $\sigma_{{\rm viz},i}^2 = \sum_j J_{ij}^2\,\sigma_{q,j}^2$, where $J$ is the Jacobian of the mapping. They depend mainly on $J$, that is, on how strongly the mapping stretches around a source, and little on $\sigma_q$, which explains only 1.2\,\% (bright) and 0.6\,\% (faint) of the variance of $\log\sigma_{\rm viz}$. They are therefore small inside the main groups and large in the sparse regions between them (Fig.~\ref{fig:viz_err_map}).
 
\begin{figure}[t]
\centering
\includegraphics[width=0.49\textwidth]{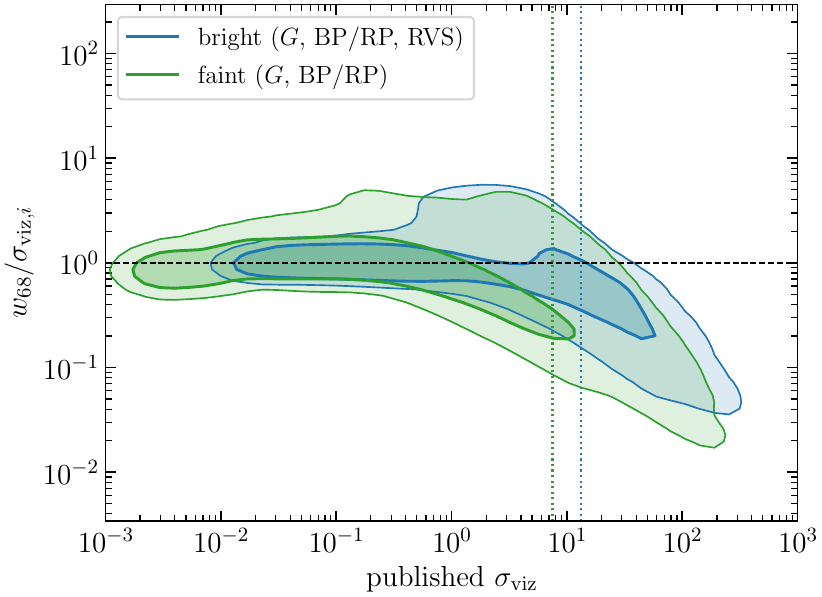}
\caption{68\,\% half-width $w_{68}$ of 500 samples of the latent posterior projected through the mapping, relative to the published visualisation uncertainty $\sigma_{{\rm viz},i}$ (geometric mean of the ratios for the two coordinates), as a function of the published combined uncertainty $\sigma_{\rm viz}$, for the bright (blue) and faint (green) models. Dotted vertical lines mark the thresholds of 13.31 (bright) and 7.51 (faint).}
\label{fig:u3}
\end{figure}

To test the linear approximation, we drew 500 samples from the latent posterior of each source, passed them through the mapping, and compared the 68\,\% half-width $w_{68}$ of the projected samples (half the distance between their 16th and 84th percentiles, equal to the standard deviation for a Gaussian but insensitive to outliers) with the published uncertainty of each coordinate. The agreement depends only weakly on the latent uncertainty (Spearman correlation of 0.19 for the bright and 0.27 for the faint model). Consistent with the dominance of the Jacobian found above, the agreement depends instead on how strongly the mapping stretches, as measured by $\sigma_{\rm viz}$ (Fig.~\ref{fig:u3}). For most sources below the 99th percentile of $\sigma_{\rm viz}$, the threshold used in Sect.~\ref{sec:atlas}, $w_{68}$ agrees with the published uncertainty, although for a minority the samples spread much more widely. Above the threshold, the samples form a narrow core, 4 to 5 times narrower than the published uncertainty. 
The published visualisation uncertainties thus give the width of the projected posterior well for most sources, but underestimate its tails, and positions above the threshold should be treated as unreliable.
 

\newpage
\onecolumn
\section{ADQL queries for the \gaia archive} \label{app:queries}

\begin{lstlisting}[caption={Sources with primary photometry are identified by checking the following flag (bit 1).}, label={lst:primaries}]
SELECT source_id
FROM gaiadr4.all_source_photometry
WHERE MOD(FLOOR(phot_proc_flag/2), 2) = 1
\end{lstlisting}

\begin{lstlisting}[caption={Visualisation coordinates of the sources in the bright sample ($G \leq 15$). The $13.31$ threshold corresponds to the 99th percentile of the combined errors. The equivalent threshold for the faint sample (\texttt{model\_name=VADE\_FAINT}) is $7.51$.}, label={lst:unsupervised_viz_query}]
SELECT source_id, visualization_coordinate1, visualization_coordinate2
FROM gaiadr4.vari_unsupervised
WHERE model_name = 'VADE_BRIGHT'
AND  visualization_coordinate1_error * visualization_coordinate1_error
   + visualization_coordinate2_error * visualization_coordinate2_error
   < 13.31 * 13.31
\end{lstlisting}

\begin{lstlisting}[caption={Latent variables of the bright sources in the unsupervised table, with the best class predicted by the supervised classification for the sources outside its training set. The field \texttt{classifier\_name} distinguishes the results of the one-versus-rest classifiers (\texttt{Ovr}) from their cross-validation results (\texttt{OvrCv}), which exist only for the training sources \citep{DR4-DPACP-258}.}, label={lst:with_labels_query}]
SELECT unsup.source_id, unsup.latent_coordinates, unsup.latent_coordinates_error,
sup.classifier_best_class_name
FROM (
    SELECT source_id, latent_coordinates, latent_coordinates_error
    FROM gaiadr4.vari_unsupervised
    WHERE model_name = 'VADE_BRIGHT'
) AS unsup
JOIN (
    SELECT source_id, classifier_best_class_name
    FROM gaiadr4.vari_classifier_result
    WHERE classifier_name = 'Ovr' AND used_in_training = 'False'
    AND classifier_best_class_name IS NOT NULL
) AS sup USING (source_id)
\end{lstlisting}

\begin{lstlisting}[caption={Sample of $59\,474$ $\gamma$\,Dor candidates recovered from the bright latent space. Includes the parameters required to place them in a colour-magnitude diagram as in Fig.~\ref{fig:cmd}. Includes the cuts discussed in Sec.~\ref{sec:cmd}, including the requirement that the hybrid and Lomb--Scargle frequencies coincide, but not the final colour cut. Only the spin-frequency cuts are omitted, as no harmonic falls within the frequency range of this class. }, label={lst:boxes}]
SELECT source_id, phot_g_mean_mag, bp_rp, parallax,
ap_xp.ag_gspphot, ap_xp.ebpminrp_gspphot
FROM gaiadr4.vari_unsupervised AS u
JOIN gaiadr4.spurious_signal AS s USING (source_id)
JOIN gaiadr4.vari_classifier_feature AS f USING (source_id)
JOIN gaiadr4.gaia_source USING (source_id)
JOIN gaiadr4.ap_xp USING (source_id)
WHERE u.model_name = 'VADE_BRIGHT' AND parallax_over_error > 5
AND u.visualization_coordinate1_error * u.visualization_coordinate1_error
  + u.visualization_coordinate2_error * u.visualization_coordinate2_error < 13.31 * 13.31
AND ((u.visualization_coordinate1 BETWEEN 9.45 AND 10.95
      AND u.visualization_coordinate2 BETWEEN -19.50 AND -14.50)
  OR (u.visualization_coordinate1 BETWEEN 8.5 AND 9.5
      AND u.visualization_coordinate2 BETWEEN -15.5 AND -14.50)
  OR (u.visualization_coordinate1 BETWEEN 8.0 AND 8.5
      AND u.visualization_coordinate2 BETWEEN -14.5 AND -13.5))
AND (s.phot_g_scanangle_sig24 IS NULL OR NOT (s.phot_g_scanangle_sig24 > 7.984
  OR (s.phot_g_scanangle_sig24 BETWEEN 5.469 AND 7.984
  AND s.astro_scanangle_sig35 IS NOT NULL AND s.astro_scanangle_sig35 > 3.715)))
AND f.hybrid_frequency BETWEEN 0.7 AND 3.2 AND f.ls_frequency_fap_log10_g_fov < -3
AND ABS(f.hybrid_frequency - f.ls_frequency) < 0.0005
\end{lstlisting}

\end{appendix}

\end{document}